\documentclass{aa}  

\usepackage{graphicx}
\usepackage[varg]{txfonts}
\usepackage{textgreek}
\usepackage{upgreek}
\usepackage{xcolor}
\usepackage{wasysym}
\usepackage{caption}
\usepackage{subcaption}
\usepackage{amsmath}
\usepackage{placeins}
\usepackage{ulem}
\usepackage{hyperref}
\hypersetup{
  colorlinks   = true,    % Colours links instead of ugly boxes 
  urlcolor     = blue,    % Colour for external hyperlinks
  citecolor    = blue      % Colour of citations
}
\newcommand{\hii}{H\,{\sc ii}}

\begin{document} 

   \title{The MPIfR-MeerKAT Galactic Plane Survey}
   \subtitle{IV. Setup and initial results of the Galactic Centre survey}

 \author{Isabella Rammala-Zitha\inst{\ref{mpifr}}\thanks{Email: irammala@mpifr-bonn.mpg.de}
        \and Robert S. Wharton\inst{\ref{mpifr}}
        \and Jonah Wagenveld\inst{\ref{mpifr}}
        \and Aritra Basu\inst{\ref{dza},}\inst{\ref{tls},}\inst{\ref{mpifr}}
        \and Yik Ki Ma \inst{\ref{mpifr}}
        \and Sui Ann Mao \inst{\ref{mpifr}}
        \and Kamalpreet Kaur \inst{\ref{mpifr}}
        \and Michael Kramer \inst{\ref{mpifr}}
        \and Ewan~D.~Barr \inst{\ref{mpifr}}
        \and Vishnu Balakrishnan \inst{\ref{cfa},}\inst{\ref{mpifr}}
        \and Andreas Brunthaler \inst{\ref{mpifr}}
        \and Sarah Buchner \inst{\ref{sarao}}
        \and David Champion \inst{\ref{mpifr}}
        \and Matthias Hoeft \inst{\ref{tls}}
        \and Arshia Jacob \inst{\ref{ukoeln},\ref{mpifr}}        
        \and Sarwar Khan \inst{\ref{mpifr}}
        \and Hans-Rainer Kl\"ockner \inst{\ref{mpifr}}
        \and Carsten K\"onig \inst{\ref{mpifr}}
        \and Prajwal V. Padmanabh \inst{\ref{aei},\ref{leibniz}}
        \and Wolfgang Reich \inst{\ref{mpifr}}
        \and Michael Rugel \inst{\ref{dza}}
        \and Sarrvesh Sridhar \inst{\ref{skao}}
        \and Ben Stappers \inst{\ref{manu}}
        \and Vivek Venkatraman Krishnan \inst{\ref{mpifr}}        
        \and Olaf Wucknitz \inst{\ref{mpifr}}
     }

   \institute{Max-Planck-Institut f\"ur Radioastronomie, 
              Auf dem H\"{u}gel 69, 
              53121 Bonn, Germany \label{mpifr}
        \and
        Deutsches Zentrum f\"ur Astrophysik, Postplatz 1, 02826 G\"orlitz, Germany \label{dza}
        \and
        Th\"uringer Landessternwarte, Sternwarte 5, 07778 Tautenburg, Germany \label{tls}
        \and
        Center for Astrophysics | Harvard \& Smithsonian, Cambridge, MA 02138-1516, USA \label{cfa}
        \and
        South African Radio Astronomy Observatory, Liesbeek House, River Park, Cape Town, 7705, South Africa \label{sarao}
        \and
        I. Physikalisches Institut, Universit\"at zu K\"oln, Z\"ulpicher Str. 77, 50937 K\"oln, Germany \label{ukoeln}
        \and
         Max-Planck-Institut f\"ur Gravitationsphysik (Albert Einstein Institute), 30167 Hannover, Germany \label{aei}
        \and
        Leibniz Universit\"at Hannover, 30167 Hannover, Germany \label{leibniz}
        \and
        SKA Observatory, Jodrell Bank, Lower Withington, Macclesfield SK11 9FT, United Kingdom \label{skao}
        \and
        Jodrell Bank Centre for Astrophysics, Department of Physics and Astronomy, The University of Manchester, Manchester M13 9PL, United Kingdom \label{manu}
            }

   \date{Received YYYY XY, XXXX; accepted YYYY XY, XXXX}
 
  \abstract{
  The Galactic Centre (GC) is among the most compelling regions in the Milky Way for investigating extreme astrophysical processes. However, due to its complexity, its physical processes and radio source population remain poorly constrained, partly due to the lack of observations that simultaneously provide sensitivity and angular resolution. 
  The MPIfR-MeerKAT Galactic Plane Survey -- Sagittarius\,A*, with a total of 200 hours of observing time, aims to provide a comprehensive and uniquely detailed view of the GC. We present the survey design and early results from the first observation of this survey. Using an 8-hour observation with the MeerKAT radio telescope at 2.6 - 3.5 GHz, we produce a full intensity map of the GC covering an area of $52\arcmin \times 46\arcmin$ centred on Sagittarius\,A*, achieving a resolution of $2\farcs6$ with an rms noise of $\sigma \rm \approx 55\,\upmu Jy\,beam^{-1}$ and the dynamic range of $\approx 1.7\times 10^4$. 
  We use the broadband data to study the spectrum of the radio continuum emissions and constrain their properties. By estimating the emission measure of some of the extended \hii\ regions, we show that at 3 GHz, the radio continuum emission is entirely from free--free emission. Contrary to this, the Arches filaments show evidence of mostly synchrotron emission. In parallel, we combine high-pass filtering techniques with source-finding tools to recover 430 unresolved sources. From their spectral indices, we find that a significant fraction of the population consists of flat-spectrum sources. From the normalised source count distribution, we measure an excess of compact sources with at least a factor of three above a flux density threshold of $380\,\upmu$Jy compared to what is predicted from extragalactic counts. This suggests that the majority of compact sources within the inner square degree are likely of Galactic origin. The preliminary results presented here demonstrate the potential of the full MMGPS-Sgr\,A* survey to uncover previously undetected populations of objects in this extreme environment. 
  }

   \keywords{Galactic Centre – radio continuum – methods: observational – techniques: interferometric}

   \maketitle
%
%________________________________________________________________

\section{Introduction}

The centre of the Milky Way offers the nearest example of a galactic nucleus. This region hosts a supermassive black hole (SMBH), Sagittarius A* (Sgr\,A*) \citep{genzel1997nature,schodel2002,Ghez2005,Gillessen2009,GRAVITY2018}, dense and massive stellar population \citep{figer1999,serabyn1999,genzel2010}, dense molecular clouds \citep{Morris+1996}, strong magnetic fields \citep{Yusef-Zadeh+1984,Yusef-Zadeh+2022}, and a turbulent and ionised interstellar medium \citep[ISM,][]{ferriere2007}, all concentrated within a few hundred parsecs of the Galactic nucleus. This complex environment makes the Galactic centre (GC) a unique laboratory for studying astrophysical processes under such conditions. 
Owing to its extreme conditions, GC sources emit across the electromagnetic spectrum, and as such the region has consequently been observed across the electromagnetic spectrum \citep[][]{balick+brown1974, becklin1968, watson1981, mayer1998, zylka1992}. Although the emission mechanisms across the spectrum differ widely, they are shaped by the dense and complex environment of the GC. Understanding the processes that govern the transport of relativistic particles, the flow of gas in the vicinity of an SMBH, the properties of the magnetic fields in the Galactic core, and the distribution of thermal free electrons, in turn, enables the development of a detailed framework for how galactic nuclei evolve and sustain high star formation rates.

Radio continuum observations are well suited for the detailed studies of the 
GC region because they suffer far less obscuration than higher-frequency wavebands, such as in the near-infrared, optical, and X-ray. In addition, radio interferometry provides a substantially higher angular resolution than the typical single-dish sub-millimetre and far-infrared observations, enabling us to resolve structures within the dense and dusty regions of a few parsecs around the GC. High-resolution continuum imaging traces both thermal sources such as \hii\ regions and planetary nebulae \citep[e.g.][]{law2008,Mills+2011}, and non-thermal synchrotron emission from supernova remnants, magnetised filaments, and cosmic ray electrons \citep{Yusef-Zadeh+1984,Morris+1996,law2008}. Thus, a robust census of emitting structures and distinguishing their properties is essential to comprehend the energy budget and star formation feedback in the GC region.

Besides studying the properties of diffuse emission, a detailed characterisation of radio continuum emission from point-like sources is important for understanding the population of radio sources and their dynamics around the GC. Of particular interest is identifying previously undiscovered pulsars in and around the GC. According to several studies, a population of undiscovered millisecond pulsars (MSPs) around the GC is likely responsible for the observed $\gamma$-ray excess as an alternative to models of dark matter annihilation \citep{bartels2016,gautam2022,malyshev2025}. Additionally, some studies show that the properties of such pulsars (their numbers, spin periods, and recycling fractions) can be used to trace the cumulative effect of the star formation history and dynamic interactions \citep{Kramer2005,pfahl2004,wharton2012}. As such, detecting these pulsars will directly probe the central gravitational potential and constrain the mass distribution, while also providing astrophysical laboratories for testing theories of gravity in the strong-field regime of a SMBH \citep[e.g.][]{wex1999,liu2012}.

However, discovering pulsars in the GC has proven to be challenging. Propagation effects in the dense GC region, particularly pulse broadening, necessitate high-frequency searches for pulsars in the traditional time domain. These are further hindered by the intrinsically steep radio spectra of the pulsar population \citep[e.g.][]{jankowski2018,posselt2023}. In contrast, continuum imaging at arcsec resolutions is less affected by scattering effects, and thus can provide meaningful insights by identifying candidate pulsars towards which a deep time-domain search could be performed.

Beyond pulsar studies, the GC region also provides a unique laboratory for investigating magnetised ISM under extreme conditions where the gas density, star formation rate, and gravitational field are all enhanced. Other radio tracers that can be utilised to probe the GC ISM, in addition to radio pulsars, include Faraday rotation effects exhibited by linearly polarised sources \citep[e.g.][]{eatough2013,livingston2021}, diffuse continuum emission from \ion{H}{ii} regions, supernova remnants, and non-thermal filaments \citep[NTFs; e.g.][]{pare2019,heywood2022}, as well as multiple hydrogen, helium, and carbon recombination lines spectral lines in emission and/or absorption \citep[e.g.][]{Bolton1964,Genzel1979,Lang2001,Weatherhead2024}.

The scientific goals mentioned above are addressed with the MPIfR-MeerKAT Galactic Plane Survey \citep[MMGPS;][]{padmanabh2023}, specifically the MMGPS-Sgr\,A* sub-survey. The program is designed to use the MeerKAT radio telescope \citep{Jonas2016} to conduct a unique survey of the inner GC field over the 1.97–3.5 GHz frequency range. 
With 200 hours of dedicated observations, covering a $0\fdg8$  diameter region centred on Sgr A*, the MMGPS-Sgr\,A* provides a deep, high-resolution ($\approx\!\!2\farcs5$) view of the region at decimetre wavelengths. Similar to the general MMGPS setup described in \citet[][]{padmanabh2023}, the MMGPS-Sgr\,A* is also fully commensal. The additional backends (\texttt{FBFUSE}, \texttt{APSUSE}, and \texttt{TUSE}) \citep{Barr2017,padmanabh2023} provided by the MPIfR, in collaboration with the MeerTRAP Large Science Project \citep{rajwade2020}, enable the MMGPS-Sgr\,A* survey 
to record broadband correlated visibility data for imaging simultaneously, and time-series data from the beamformer to search for periodic pulsar signals. Additionally, the ability to select a high channel resolution enables 
spectro-polarimetry with sensitivity to large Faraday depths and spectral lines such as hydrogen radio recombination lines and the ground state lines of the CH radical \citep{padmanabh2023}.

Although the 200-hour survey time was primarily motivated by the required sensitivity for the time-domain search for GC pulsars, the full survey will also improve sensitivity to the population of faint emission in both continuum and polarisation. The repeated broadband observations of the same field will enable the detection and characterisation of transient and variable sources that would otherwise be missed in a single observation.

In this paper, we introduce the survey design and present initial results from the first 8~hours of data at 3~GHz. The paper is organised as follows. In Section~\ref{sec:Obs&data}, we describe the observing setup, calibration, and imaging. In Section~\ref{sec:totI_image}, we present the 3~GHz total intensity map and examine several notable thermal and non-thermal structures in the GC. In Section~\ref{sec:spec}, we examine the spectral properties of several extended sources. In Section~\ref{sec:sourceCat}, we present our unresolved source catalogue and discuss a few notable sources. Finally, we conclude with a discussion and outlook for the full survey in Section~\ref{sec:discussion}.

\begin{table}[]
    \centering
    \caption[]{Survey pointings and the total integration. Columns indicate pointing IDs, their positions in galactic co-ordinates, and total integration time.}

    \label{tab:pointings}
    \begin{tabular}{cccc}
    \hline 
        \textbf{Pointing} & \textbf{Longitude} & \textbf{Latitude} & \textbf{Integration}\\
                ID             &  ($\ell$; $^\circ$) & ($b$; $^\circ$) & (min)\\
        \hline
        GC00 & 359.9442 & $-0.0460$  & 60 \\ 
        GC01 & 359.9870 & $-0.1163$ & 40 \\ 
        GC02 & 359.9178 & $-0.1300$ & 40\\ 
        GC03 & 359.8643 & $-0.0948$ & 40\\ 
        GC04 & 359.8577 & $-0.0314$ & 40\\ 
        GC05 & 359.9016 & $+0.0236$ & 40\\ 
        GC07 & \phantom{00}0.0241 & $+0.0027$ & 40\\ 
        GC08 & \phantom{00}0.1176 & $-0.0761$ & 40\\ 
        \hline
    \end{tabular}
    \tablefoot{ GC00 is centred on Sgr A*, and all but pointing GC08 are offset by $\approx 5\farcm3$.\footnotemark Detailed description of the observational setup is discussed in Section~\ref{sec:Obs&data}.}
\end{table}
\footnotetext{The pointing GC08 is offset by $10\farcm6$ to improve sensitivity on the GC `brick', which is a prime area for spectroscopic searches for CH emission lines.}

\section{Observations and data processing}\label{sec:Obs&data}
 
The MMGPS-Sgr\,A* survey uses the MPIfR S-band receiver system installed on the MeerKAT telescope at three sub-bands (S1, S3, and S4), providing a continuous frequency coverage between 1.97 and 3.5~GHz. 
The survey is centred on Sgr\,A* at RA(J2000) = 17$^{\rm h}$45$^{\rm m}$40\fs04 and Dec(J2000) = $-29^{\circ}$00\arcmin28\farcs1 and is designed such that tied-array pulsar search beams are placed on Sgr\,A* throughout all observations.
To cover a larger area ($\approx\! 1\degr$) while maintaining sensitivity to extended continuum features, we define eight pointings with angular offsets of $\approx 5\farcm3$ from the centre (pointing GC00), such that Sgr\,A* is maintained within the half-power width of the primary beam for all pointings. 
Table~\ref{tab:pointings} summarises the survey pointing IDs, positions, and total integration for each. The resultant pointings form a hexagonal pattern centred on Sgr\,A*. Unlike other pointings, the pointing GC08 is offset by $10\farcm6$ from GC00 to increase sensitivity for spectroscopic studies of the molecular cloud G0.253+0.016 \citep[also known as the `Brick',][]{gusten1983,lis1994,johnston2014}.  
In this paper, we present the continuum data results from the first 8-hour observation conducted on 21 March 2024, with 55 MeerKAT antennas at the S4 sub-band (3.1 GHz). The following sections discuss the corresponding data reduction and imaging procedures used.

\subsection{Data acquisition}
\label{ssec:data_acq}

The visibility data were recorded with the \texttt{c875M32k} correlator configuration, which provides a bandwidth of 875\,MHz with 32,768 channels (i.e. a spectral resolution of 26.703\,kHz) in the S4 sub-band, covering a frequency range from 2.625 to 3.5\,GHz. Within this band, multiple hydrogen, helium, and carbon recombination lines are expected \citep[e.g.][]{zhao1993,Law2009,hurley-walker2024}. Additionally, three ground-state hyperfine-structure transitions of CH are covered within this frequency range near 3.3 GHz. Thus, the fine frequency resolution enables the probing of the kinematics of the ionised gas with high a precision.

All four correlator products were recorded with an 8\,s dump rate. The flux density and bandpass calibrator, PKS\,J1939$-$6342, was observed for 5\,min in the beginning, followed by a 5\,min scan on the polarisation calibrator 3C\,286 to enable full polarisation calibration. Thereafter, 2\,min scans on the secondary calibrator PKS\,J1830$-$3602 were interleaved between 20\,min scans of each of the nine pointings (GC00 to GC08). 
The data presented here are of an 8-hour observation that was distributed over these pointings. Each pointing received a total of 40\,min, except for GC00, which was observed for 60\,min. The 20\,min scans were separated by 0.85\,hr in hour angle to improve the {uv} coverage.
After about 3 hours of target scans, and at the end of the observations, PKS\,J1939$-$6342 was observed to ensure stable bandpass solutions.
While 3C\,286 was observed to calibrate the absolute polarisation angle, in this paper we focus on the total intensity calibration of the MMGPS-Sgr\,A* data. The polarisation calibration and the results for the same will be presented in a future publication (Y. K.\,Ma et al., in preparation).

\subsection{Data calibration} 
\label{sec:dataanalysis}

The data were calibrated and imaged using the fully automated MMGPS imaging pipeline developed in-house as a joint effort between the Max-Planck-Institut f\"ur Radioastronomie (MPIfR) and the Th\"uringer Landessternwarte (TLS). The pipeline contains a suite of packages for specific purposes, wherein end-to-end processing (i.e.\ flagging, full Stokes calibration, self-calibration and imaging) is performed. We used a combination of tasks in \texttt{CASA} \citep{casa2022} and \texttt{tricolour}\footnote{\url{https://github.com/ratt-ru/tricolour}} \citep{Hugo2022} for flagging. 
Below, we present a brief description of the data analysis procedure adopted for the MMGPS imaging pipeline. A detailed overview of the pipeline will be presented in the early science paper of MMGPS (A.\,Basu et al., in preparation).

For the purpose of continuum imaging, the data recorded at a high spectral resolution were averaged to 4096 channels of 106.8\,kHz each, and Hanning-smoothing was applied to reduce the effect of Gibbs ringing that may arise from narrow-band radio frequency interference (RFI). Initial data calibrations and automated flagging were then iteratively performed to remove data affected by RFI.
%telescope operations and known RFI affected frequencies} (3105--3120\,MHz and 3400--3406\,MHz).
Once satisfactory solutions were obtained, full Stokes calibration was performed and transferred to the target pointings. For this, the data were divided into 16 sub-bands of 56\,MHz each, i.e. a fractional bandwidth of $\Delta\nu/\nu \lesssim 0.02$, to reduce the effect of bandwidth smearing on scales significantly below the angular size of the synthesised beam in each of the sub-bands. The flux density calibrator, PKS\,J1939$-$6342, was used to solve for the delay and the bandpass using the Stevens-Reynolds absolute flux density model \citep{partridge2016}. The secondary calibrator, J1830$-$3602, was used to solve for the time-dependent complex gain. Then the delay, bandpass, and complex gain solutions were applied to the pointings listed in Table~\ref{tab:pointings}.

\subsection{Self-calibration and imaging}\label{subsubsec:selfcal}

The flux density and phase-calibrated GC data were then self-calibrated to obtain the final images. Self-calibration for each of the nine GC pointings and each of the 16 sub-bands was performed independently, wherein the \texttt{WSClean} package\footnote{\url{https://gitlab.com/aroffringa/wsclean}} \citep{offringa-wsclean-2014} was used during imaging to obtain a sky model, and \texttt{CASA} was used to solve for the complex gains. This approach avoids averaging real frequency-dependent structures, prevents creating artificial spectral artefacts and reduces cross-contamination from spectral windows affected by RFI. Three rounds of {phase-only} self-calibration were performed by progressively reducing the solution interval from 60\,s down to integration time level, while also decreasing the minimum {uv}-cutoff from $1800\,\lambda$ to $300\,\lambda$ and increasing Briggs' robust weighting from $-1$ to $0$ during each round to increase the sky-model complexity. Finally, one round of amplitude and phase self-calibration was performed using a 5-min solution interval and a robust weighting of $+0.3$.

After applying self-calibration solutions to the nine pointings, final imaging was performed. In this paper, we present the relatively high-resolution images generated using all available baselines with Briggs' robust weighting of $-1.5$. Deconvolution was carried out in \texttt{WSClean} by combining all 16 sub-bands, with multiscale enabled to model complex, extended structures. The number of scales was limited to six to prevent issues associated with very large scale components. To model the frequency variation across the band, we used a third-order polynomial by setting the parameter \texttt{-fit-spec-pol} in \texttt{WSClean} as 3. This provided resolutions between $2\farcs55\times2\farcs08$ and $2\farcs28 \times 1\farcs99$ for the multi-frequency synthesis (MFS) images at 3.057\,GHz of the nine GC pointings averaged over the effective bandwidth of 0.775\,GHz after flagging.  
To study the radio continuum spectrum of the plethora of structures seen in the GC region, we also produced eight 97\,MHz-wide sub-band images for each of the nine pointings centred at 2.72, 2.82, 2.91, 3.01, 3.11, 3.20, 3.30, and 3.40\,GHz. Similar to the MFS images, all nine pointings were combined into a single mosaic at each of the eight sub-bands after being convolved to a common resolution of $3\farcs2$ (i.e. the poorest resolution at the 2.72\,GHz sub-band).

For the MFS images, we achieve a rms noise of about $100\,\rm \upmu Jy\,beam^{-1}$. The expected rms from the MeerKAT's sensitivity calculator\footnote{\url{https://apps.sarao.ac.za/calculators/continuum}} for a typical extragalactic sky is approximately $12\,\rm \upmu Jy\,beam^{-1}$ for a 40\,min on-source observation at 2\arcsec resolution. However, for the GC region, we have to consider the significantly stronger $T_{\rm sky}$ estimate from \citet{law2008}. Taking this into account, we expect the thermal rms at 3\,GHz to be between 27--30\,$\rm \upmu Jy\,beam^{-1}$ in our observation. In contrast, the typical rms we achieved per pointing (before mosaicing) is about $3 \times$ larger. We attribute the excess rms noise to several factors. Firstly, while MeerKAT is designed such that 70\% of the antennas are concentrated within the $1\,\rm km$ core \citep{Jonas2016}, the missing zero-spacing combined with short integration (40--60\,min per pointing) results in a sparsely sampled {uv} coverage. As such, the substantial side-lobe structures, coupled with diffuse emission that is not well modelled, cause incomplete deconvolution of the complex extended GC emission. Second, with very bright sources in the field (for example, Sgr\,A* measuring about $827\,\rm mJy$ in our data; \citealt{Kaur2026}), small fractional calibration errors can produce substantial residuals larger than the thermal noise. Therefore, these data presented here are not limited by thermal noise, and we expect additional future observations to increase {uv} coverage and enable joint deconvolution of the pointings. We shall assess how close the sensitivity approaches the thermal noise limit as the survey observations are combined.

\begin{figure*}
    \centering
    \includegraphics[width=\textwidth]{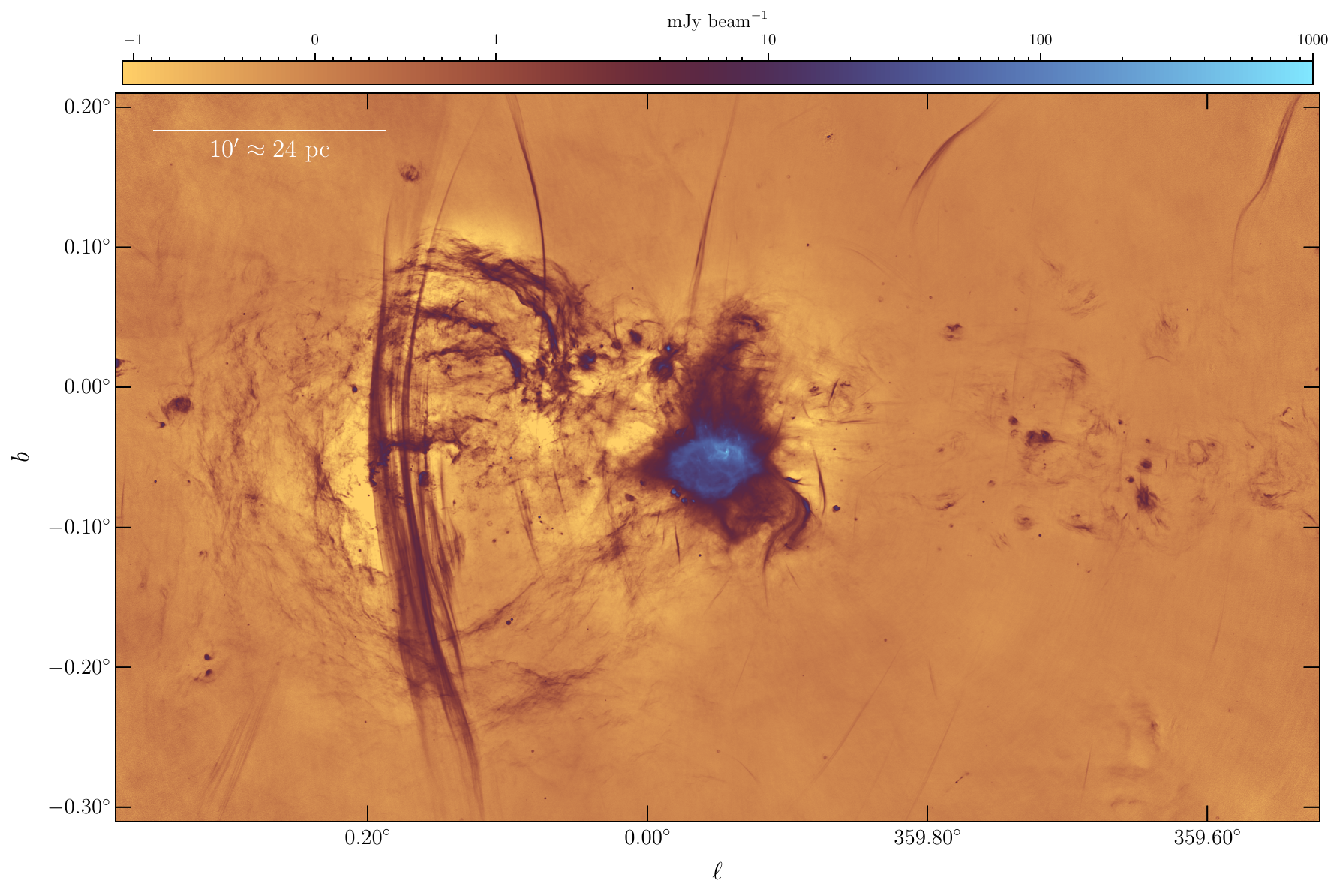}
    \caption{Total intensity map of the GC region at 3 GHz with an angular resolution of 
             $2\farcs6\times2\farcs6$.  With a peak value of $S_{\rm max} = 0.94~{\rm Jy~beam}^{-1}$ and a typical noise level of $\sigma \approx 55~{\rm \mu Jy~beam}^{-1}$, the map has a dynamic range of ${\rm DR} \approx 1.7\times10^4$.  The colour scale is linear from 
             $-1$~mJy to $+1$~mJy and then logarithmic beyond that.  The white scale bar 
             shows $10\arcmin$, which corresponds to about 24~pc at 8.3~kpc.} 
    \label{fig:totI_image}
\end{figure*}

\subsection{Primary beam correction and mosaicking}
\label{subsec:pbcorr&mosaic}
With the per-pointing total intensity images obtained above, we first applied primary beam corrections before proceeding with the mosaicking procedures. The primary beam attenuation level maps were obtained using the primary beam models from \texttt{katbeam}\footnote{\url{https://github.com/ska-sa/katbeam}}. For the sub-band images, the primary beam model was evaluated at the corresponding central frequency listed above. As the MFS images were created by taking a weighted average of the sub-band images, the MFS primary beam models were created in the same way with a weighted average of the sub-band primary beam models as described in \citet{ranchod2025}. After each of the pointings was corrected for the primary beam attenuation, they were then convolved to a common resolution ($2\farcs6$ for the MFS and $3\farcs2$ for the sub-band images) before mosaicking. The choice of resolution was determined by the poorest resolution among the nine pointings.

To spatially combine all images from the nine GC pointings, we adopted a linear mosaic strategy. Specifically, we first created an empty template image with the desired \texttt{wcs} gridding for the mosaic. Next, we re-projected the primary-beam-corrected images, along with the primary beam maps, to the co-ordinates of the template image using the \texttt{CASA} task \texttt{imregrid}. Finally, we calculated the flux density value at a pixel $(i,j)$ of the mosaic image ($I_{\rm mos}$) by taking the weighted mean of the corresponding pixel values of the nine input images $I_{{\rm in}, n}(i,j)$ as
\begin{equation}
I_{\rm mos}(i,j) = \frac{\sum\nolimits_{n=0}^8 w_n(i,j) \cdot I_{{\rm in},n}(i,j)}{\sum\nolimits_{n=0}^8 w_n(i,j)}.
\end{equation}
Here, $n$ represents the nine GC pointings (00 to 08), and $w_n(i,j)$ is the per-pixel weight defined as
\begin{equation}
w_n(i,j) = \left[\frac{P_n(i,j)}{\sigma_n}\right]^2,
\end{equation}
where $P_n(i,j)$ is the primary beam attenuation level\footnote{$P_n(i,j)$ is within the range of $[0, 1]$, and is divided from the original maps to perform the primary beam correction.} for image $n$ at the pixel of interest, and $\sigma_n$ is the overall noise level of image $n$. We evaluated $\sigma_n$ of each image by taking the standard deviation of the image pixel values after undergoing a sigma-clipping process (with a threshold of $6\sigma$ through 20 iterations). Finally, we further note that for pixels with $P_n(i,j) \le 0.25$, we set the corresponding value of $w_n$ as zero.

\section{Total intensity image at 3 GHz}
\label{sec:totI_image}

Figure~\ref{fig:totI_image} shows the nine-pointing total intensity mosaic over an area of $52\arcmin \times 31\arcmin$ with a resolution of $2\farcs6$ (this mosaic at 3.057 GHz will henceforth be referred to as the 3\,GHz mosaic.). The mosaic is centred on the position of Sgr~A* at $(\ell, b) = (359\fdg944, -0\fdg046)$, which is also the brightest pixel in the map ($S_{\rm max} = 0.94~{\rm Jy~beam}^{-1}$). With a typical rms noise of $\sigma \rm \approx 55\,\upmu Jy\,beam^{-1}$, the dynamic range of the map is $1.7\times 10^4$.  To effectively display the emission over this wide range, we use a colour scale that is linear from $-1$~mJy to $+1$~mJy and logarithmic beyond that. This allows us to display both the very bright central regions and the fainter structures without saturation.

Radio emission shown in our map arises from both thermal sources 
(e.g. \hii\ regions and photo-dissociation regions) and non-thermal sources (e.g. NTFs, supernova remnants, pulsars). Since these processes have different spectral properties, we made use of the eight sub-bands to derive in-band spectral index ($\alpha$, defined as $S_\nu \propto \nu^\alpha$) maps at a resolution of $3\farcs2$. We also used a Paschen-$\alpha$ (P$\alpha$) map from the Hubble Space Telescope \citep[{HST},][]{Wang+2010, Dong+2011} as a tracer of thermal free--free emission. In the following subsection, we investigate several of the most prominent structures in the map and discuss the possible origins of the radio emission.

\subsection{Sgr A complex}
\label{ssec:sgra}

\begin{figure*}
    \centering
    \includegraphics[width=\hsize]{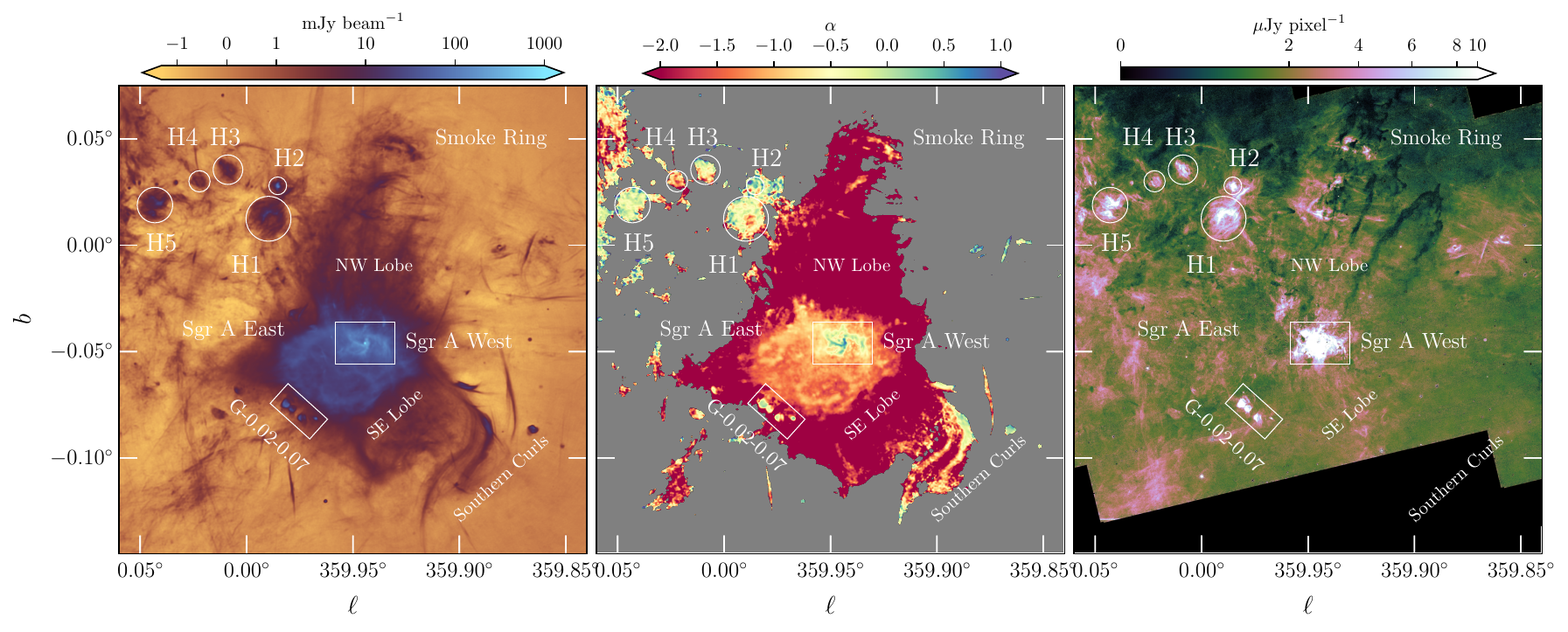}
    \caption{Images of the radio-bright region around Sgr~A* in Stokes~I 
             flux density on the left, spectral index in the middle, 
             {HST} P$\alpha$ map \citep{Wang+2010, Dong+2011}
             on the right.
             The spectral indices were computed per 
             pixel (for pixels above $1~{\rm mJy~beam}^{-1}$ in the total intensity
             image) by fitting a simple power law across eight frequency sub-bands. 
             The Sgr~A West mini-spiral shows flat or inverted spectral indices, 
             indicative of thermal emission, whereas the Sgr~A East supernova remnant 
             shows much steeper ($\alpha < -1$) spectral indices.}
    \label{fig:rbz_outflow}
\end{figure*}

Figure~\ref{fig:rbz_outflow} shows the $11\arcmin\times 12\arcmin$ region around the dynamical centre of the Galaxy in 3-GHz total intensity (left), 3-GHz in-band spectral index (centre), and {HST} P$\alpha$ (right).
This is a complex region with several structures that overlap on the sky and could be interacting with each other. We have again adopted a colour scale for the total intensity image that is linear between $-1$~mJy and $+1$~mJy and logarithmic beyond that range. This allows us to simultaneously see both the very bright ($S \gtrsim 10~{\rm mJy~beam}^{-1}$) emission around Sgr~A* and the much fainter extended emission around it. \citet{Zhao+2016} call this region the radio bright zone (RBZ) and identify several features in the NW lobe (above Sgr~A) and the SE lobe (below Sgr~A) at 5~GHz that could be the result of stellar winds or outflows from the nuclear star cluster. We clearly see both the NW and SE lobes and many of the thermal structures identified by \citet{Zhao+2016}, including the `smoke ring' ($\ell =  359\fdg93$, $b=+0\fdg05$) near the top of the NW lobe and the many clumps in the SE lobe, both of which have counterparts in the P$\alpha$ image.

Sgr~A*, the radio source associated with the SMBH at the centre of the Galaxy, is clearly seen as a $\sim 1~{\rm Jy}$ compact source. Branching out from Sgr~A* is Sgr~A~West, which appears as a three-armed `mini-spiral' and is thought to comprise thermal emission from streams of gas ionised by massive stars in the central parsec \citep{Zhao+2010}. Indeed, the spectral index map shows that Sgr~A~West displays a flat (or even inverted) spectral index ($\alpha \gtrsim 0$), as expected for optically thick free--free thermal emission. 

Moving outwards from Sgr~A*, we see the $3\arcmin$ ($\approx 7~{\rm pc}$) supernova remnant Sgr~A~East, comprising mostly non-thermal emission ($\alpha \approx -1$).  Low-frequency radio observations show that Sgr~A~West is seen in absorption against Sgr~A~East, so most (if not all) of the supernova remnant is thought to be behind Sgr~A* and Sgr~A~West (\citealt{Yusef-Zadeh+1987, pedlar1989}; but see \citealt{Mills+2026}). On the SE edge of Sgr~A~East is the \hii\ region complex G-0.02-0.07, a group of four sources (A-D) that are associated with the M-0.02$-$0.07 molecular cloud \citep{Mills+2011}.  These sources have flat spectral indices and bright P$\alpha$ emission, as expected from thermal emission in \hii\ regions.

We can also measure the spectral indices of the extended structures using the in-band spectral index map. For the NW lobe, we see that the base of the lobe ($\ell =  359\fdg96$, $b=-0\fdg03$) has a similar spectral index ($\alpha \approx -1$) to the rest of Sgr~A~East.  This steep spectral index seems to continue along the edge of the NW lobe all the way to the smoke ring, which flattens a bit to $\alpha \approx -0.5$. The base of the SE lobe ($\ell =  359\fdg95$, $b=-0\fdg09$) is even steeper ($\alpha \approx -1.5$), flattening considerably ($\alpha \approx -0.4$) in the bright southern curl ($\ell =  359\fdg89$, $b=-0\fdg09$). However, the estimated spectral indices in these regions could be steeper than the intrinsic values due to insufficient deconvolution caused by missing {uv}-spacings below $30$\,m.

\begin{figure*}
    \centering
    \includegraphics[width=0.8\linewidth]{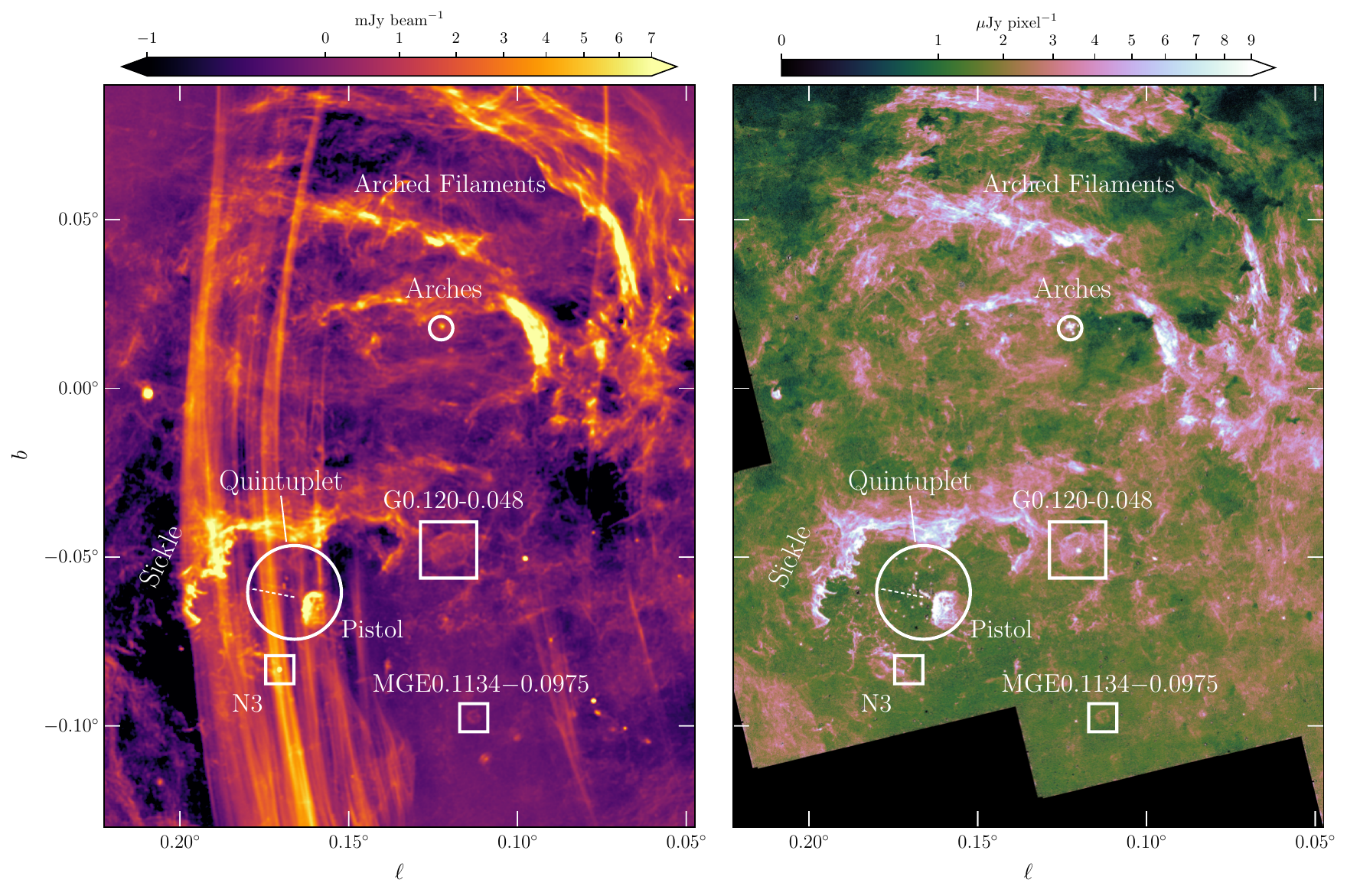}
    \caption{Images of the region around the Arches and Quintuplet young massive stellar 
             clusters in the 3~GHz radio map on the left and an {HST} P$\alpha$ map 
             \citep{Wang+2010, Dong+2011} on the right. Structures that appear in both radio and 
             P$\alpha$ are sources of thermal emission (likely caused by the ionising  
             radiation of many young massive stars), whereas structures that appear only in 
             radio are non-thermal.  
             The Arches cluster is thought to be the ionising source of the 
             bright Arched filaments.  The Quintuplet cluster is ionising the Sickle, 
             producing bright thermal emission seen in both 3~GHz radio and P$\alpha$.
             The thin NTFs show up as the bright Radio Arc and as 
             several smaller threads.  A faint, nearly horizontal, NTF is highlighted with a 
             dashed white line in the Quintuplet cluster.}
    \label{fig:ymcs}
\end{figure*}

\subsection{The Arches and Quintuplet clusters}
\label{ssec:ymcs}
The Arches and Quintuplet clusters are young ($\tau \approx 1-5$~Myr) massive ($M_\star \sim 10^4~M_\odot$) stellar clusters that dramatically impact the environment of the GC \citep{Figer+1999}.  Figure~\ref{fig:ymcs} shows these clusters and their surroundings in both our 3~GHz radio map and in a P$\alpha$ map observed with the HST using the \texttt{NICMOS} \texttt{F187N} narrow-band filter \citep{Wang+2010, Dong+2011}. Thermal emission is present in both radio and 
P$\alpha$, largely arising from ionising radiation produced by these massive clusters.

The Arches cluster ($\ell = 0\fdg12$, $b=+0\fdg02$) is an extremely dense cluster with hundreds of massive stars that provide sufficient ionising photons to fully ionise the thermal Arched 
filaments \citep{Lang+2001}.  The cluster itself is visible at radio 
wavelengths through the thermal winds of massive stars and non-thermal 
emission from colliding wind binaries \citep{Lang+2005, Cano-Gonzalez-Arches}.

The Quintuplet cluster ($\ell = 0\fdg17$, $b=-0\fdg06$) appears along the non-thermal Radio Arc in a region with several notable radio features (Fig.~\ref{fig:ymcs}). The large structure above the cluster (the Sickle) and the bright source within the cluster (the Pistol Nebula) are the most prominent \citep{Yusef-Zadeh+1984}. Both are thermal plasma ionised by massive stars \citep{Lang+1997}. The Pistol Nebula is ionised by the extremely luminous ($L \gtrsim 10^6~L_\odot$) Pistol star \citep{Figer+1998}, which is seen as a compact source in our radio map.  The Sickle is ionised by the many massive stars in the cluster, with photoionisation pillars clearly seen on one side. There is a very faint spiral (within the cluster circle of Fig.~\ref{fig:ymcs}) that has been associated with a Wolf-Rayet star embedded within the Sickle \citep{Lau+2016}. We also see another helical structure in both radio and P$\alpha$ on the edge of the Sickle.  Within the cluster itself is the very faint horizontal NTF reported by \citet{Cano-Gonzalez-Quintuplet}.

\begin{figure}
    \centering
    \includegraphics[width=\hsize]{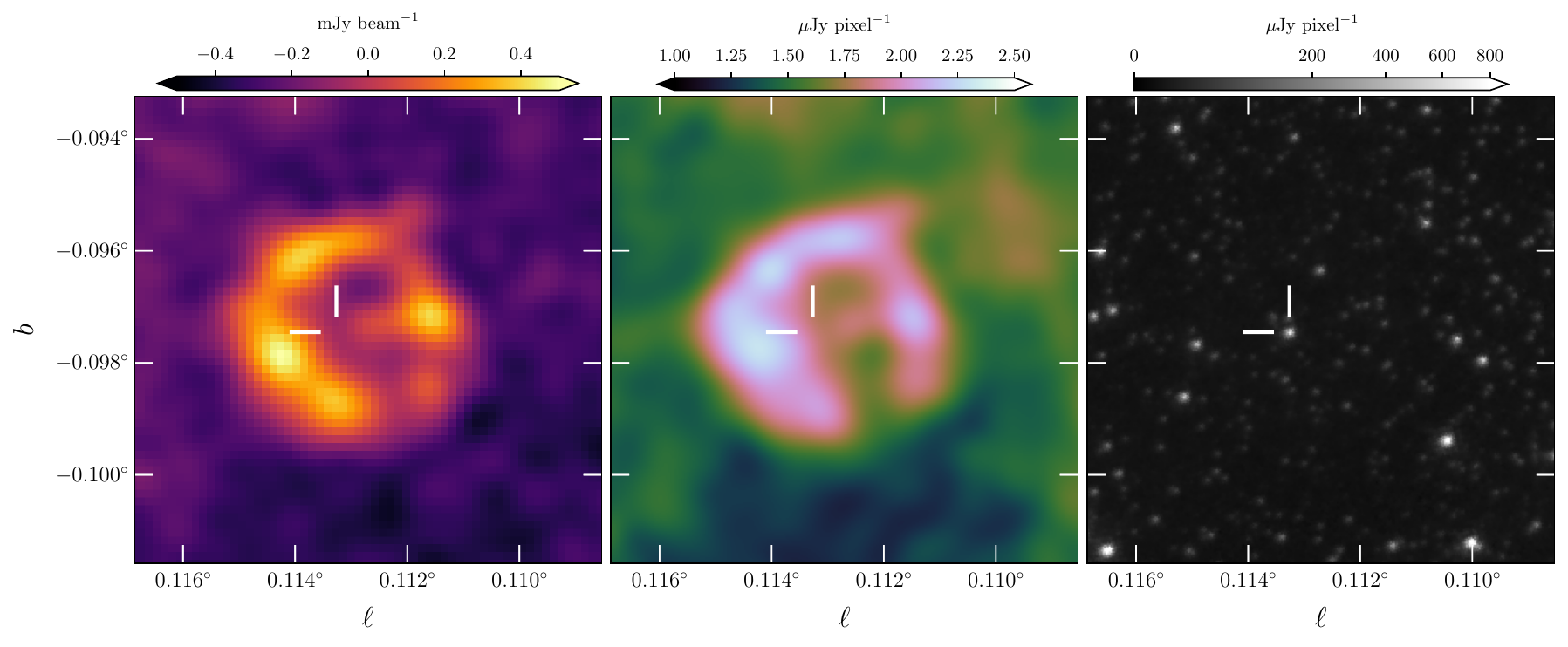}
    \caption{ Cutout images ($25\arcsec \times 25\arcsec$) of the shell 
                    MGE000.1134$-$00.0975 in our 3~GHz radio map on the left,  
                    and in {HST} maps at P$\alpha$ map in the centre and F187N 
                    at the right \citep{Wang+2010, Dong+2011}. The P$\alpha$ map 
                    has been smoothed to the same resolution as our 3~GHz radio map, while 
                    the F187N map retains the native $\approx0\farcs2$ resolution. A potentially 
                    associated star is indicated by two lines.} 
    \label{fig:shell}
\end{figure}

Beyond the two young massive clusters, there are other examples of stars ionising 
their local environment.  Just past the western edge of the Sickle is the luminous blue 
variable star G0.120$-$0.048 \citep{Mauerhan+2010}, which is seen in our radio map both 
as a central compact source and an extended 40\arcsec diameter ring-like nebula.  
About $3\arcmin$ south of G0.120$-$0.048 is another shell-like source, MGE000.1134$-$00.0975.  
First seen as an extended source in $24\,\mu {\rm m}$ emission \citep{Mizuno+2010}, it was 
identified as a potential radio shell in the 1.28\,GHz MeerKAT GC map of \citet{heywood2022}.  
In Fig.~\ref{fig:shell}, we show a zoomed-in view of the source at 3\,GHz and  
in {HST} P$\alpha$ smoothed to the resolution of our radio map. The remarkable 
similarity between radio and P$\alpha$ strongly suggests this emission is thermal. 
Unlike G0.120$-$0.048, we do not see a clear central source in either radio or P$\alpha$ 
for MGE000.1134$-$00.0975, but we identify a potentially associated star in the 
{HST} F187N continuum image.

\begin{figure}
    \centering
    \includegraphics[width=\hsize]{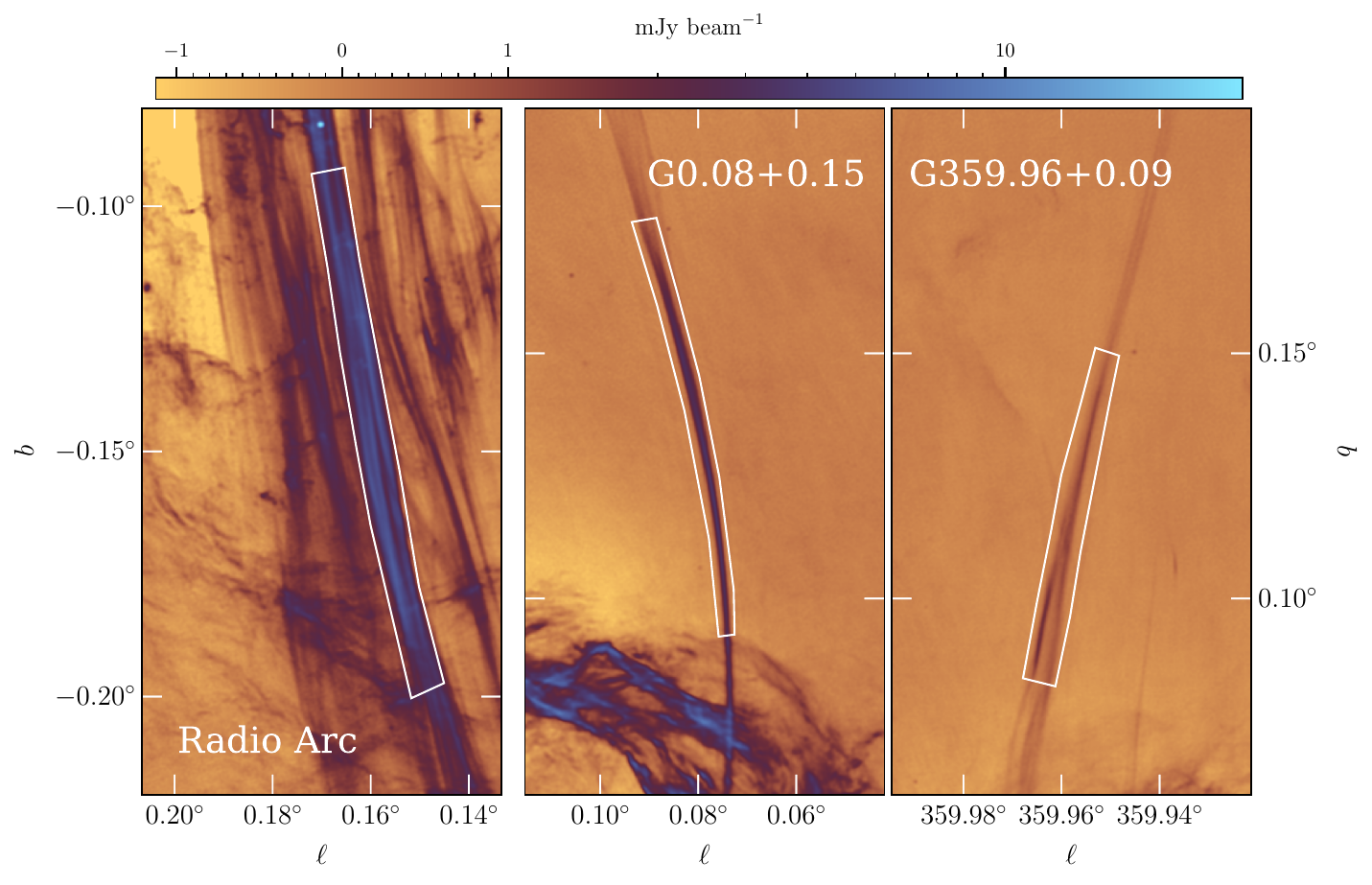}
    \caption{Three bright NTFs discussed in Section~\ref{ssec:ntfs}. 
                     The white boxes enclose the region used for determining the spectrum of each NTF. The middle and right panels are shown at the same Galactic latitude.}
    \label{fig:ntfs}
\end{figure}

\section{Spectra of prominent extended features}
\label{sec:spec}

We present here the radio continuum spectrum between 2.72 and 3.4\,GHz of some of the prominent features identified from the 3\,GHz map, and to verify the quality of flux calibration across the band and thereby the in-band spectrum. In particular, we chose a few bright regions that closely follow the {HST} P$\alpha$, such as known \hii\ regions marked in Fig.~\ref{fig:rbz_outflow} and emission from the filamentary Arches shown in Fig.~\ref{fig:ymcs}. For comparison, we also present the spectrum of a select number of the NTFs marked in Fig.~\ref{fig:ntfs}. 
The in-band spectra of Sgr\,A complex and Arches are shown in Figs.~\ref{fig:inband_spec} (a) and (b), while those for the \hii\ regions and NTFs are shown in Figs.~\ref{fig:inband_spec} (c) and (d).
We emphasise that, in this early result work on the MMGPS Sgr\,A*, we present the spectra of a selected few, relatively bright, extended features that allow us to gauge the impact of deconvolution limitations and flux density calibration quality of the data. An exhaustive study of specific feature types and their radio continuum emission mechanisms will be presented in a future work.

\subsection{Spectrum of Sgr\,A region}
\label{ssec:esgr}
\begin{figure*}
    \centering
    \includegraphics[width=\linewidth]{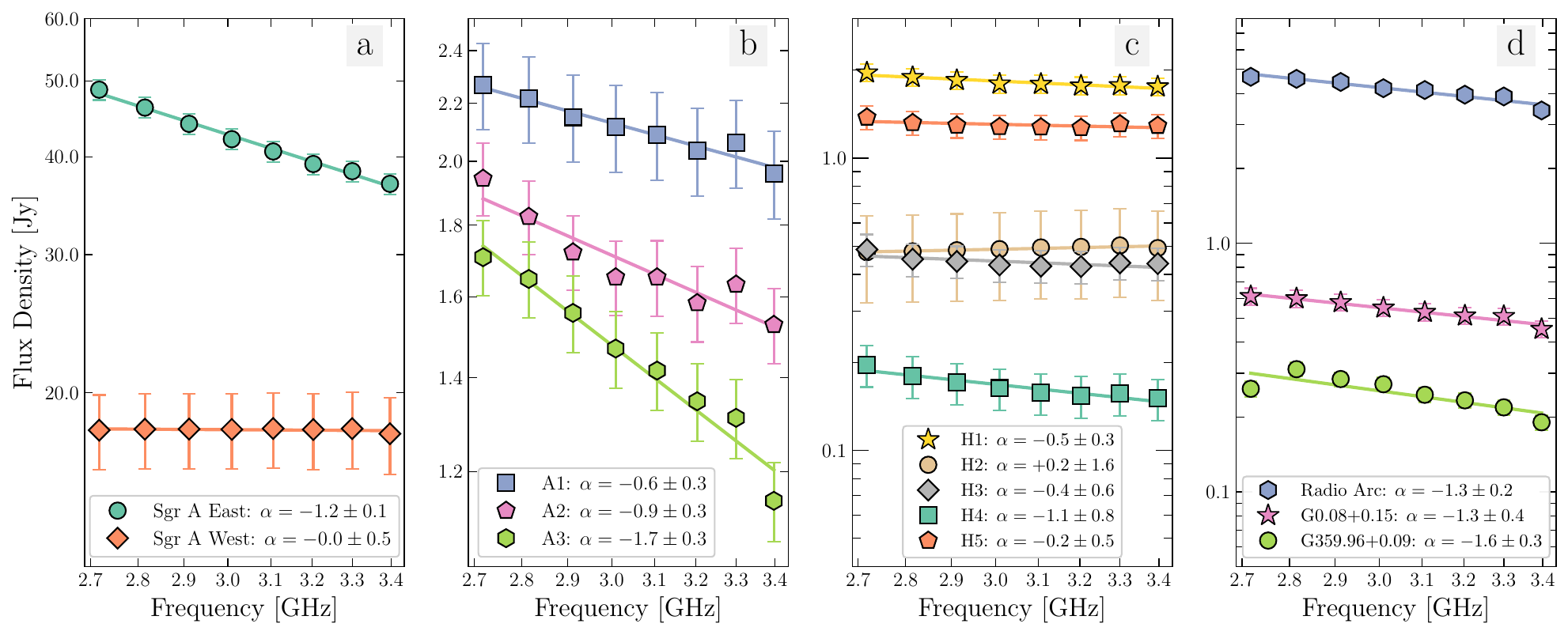}
    \caption{In-band spectra of extended sources in our 3~GHz map. 
    Panel (a) shows the two main features of the Sgr~A complex: the thermal 
            flat-spectrum mini-spiral Sgr~A~West and the non-thermal emission from 
            the supernova remnant Sgr~A~East (Figure~\ref{fig:rbz_outflow}).  Panel (b) 
            gives the spectra for three bright regions in the Arched filaments that 
            we identify in Figure~\ref{fig:ymcs}.  Panel (c) gives the spectra for 
            five sources H1-H5 located between Sgr~A and the Arched filaments 
            (Figure~\ref{fig:rbz_outflow}).  Panel (d) gives the spectra for  
            the three bright NTFs shown in Figure~\ref{fig:ntfs}.
            }
    \label{fig:inband_spec}
\end{figure*}

As discussed in Section~\ref{ssec:sgra}, Sgr~A* is surrounded by 
the thermal `mini-spiral' Sgr~A~West and the non-thermal supernova 
remnant Sgr~A~East.  Splitting the band into eight equally sized sub-bands, 
we can extract the spectra for regions surrounding each source.  Since 
Sgr~A~West overlaps with Sgr~A~East (in projection), we only consider 
regions of Sgr~A~East outside of Sgr~A~West.  The results are shown in 
Figure~\ref{fig:inband_spec}(a). Sgr~A~West has a flat spectral index ($\alpha = 0.0 \pm 0.5$), 
as expected from thermal emission.  The supernova remnant Sgr~A~East 
has a much steeper spectral index ($\alpha = -1.2 \pm 0.1$) expected  
with non-thermal emission.  Both of these agree well with previous 
radio measurements \citep[e.g.][]{pedlar1989}.

\subsection{Free--free emission in \hii\ regions}

Thermal free--free emission at radio frequencies and line emissions of hydrogen series originate from the same free electrons that scatter and recombine with ions, respectively. Hence, a close correspondence between P$\alpha$ and radio continuum emissions often indicates the latter being dominated by free--free emission, which has a characteristic flat spectrum with a free--free spectral index of $\alpha_{\rm ff} \approx -0.1$ \citep[e.g.][]{Oster1961, Dickinson2003}.
On a cursory look, we measure flat radio continuum spectra (Fig.~\ref{fig:inband_spec}(c)) for the \hii\ regions marked in Fig.~\ref{fig:rbz_outflow}, which, within the errors, have $\alpha$ between $+0.2$ to $-1$, largely consistent with that expected for optically thin free--free emission. To confirm this, below we compare the expected free--free flux density at 3\,GHz using P$\alpha$ as the tracer for some of the \hii\ regions, namely; `H1' and `H2'. For this, we first converted the extinction-corrected P$\alpha$ intensity to the equivalent H$\alpha$ intensity assuming optically thin ionised gas under local thermodynamic equilibrium. We describe the conversion and relation used to obtain an estimate of the free--free flux density ($S_{\rm ff}$) in Appendix~\ref{app:freefree}.

For the \hii\ region labelled `H1', we measure a slightly steeper slope of $\alpha =-0.5\pm0.3$, consistent within error to the expected $\alpha_{\rm ff} = -0.1$. With the median surface brightness, $F_{\rm Pa\alpha, obs} = 3.9\,{\rm \upmu Jy\,pixel^{-1}}$, and for the median extinction of $A_{\rm F190N} = 3$ estimated by \citet{Dong+2011}, $I_{\rm Pa\alpha} = 2.5 \times 10^{-14}\,{\rm erg\,s^{-1}\,cm^{-2}\,arcsec^{-2}}$. Using equations~\ref{eq:Pa2Ha} and \ref{eq:em}, we estimate ${\rm EM} \approx 0.5\,(1)\times 10^5\,{\rm cm^{-6}\,pc}$ for $T_{\rm e} = 5000\,(10000)$\,K. Using equation~\ref{eq:ff}, this corresponds to $S_{\rm ff}(3\,{\rm GHz})\approx 1.2\,(1.8)\,{\rm mJy\,beam^{-1}}$, which is in agreement with the median surface brightness of $2.8\,{\rm mJy\,beam^{-1}}$ at 3\,GHz within a factor of 1.5, suggesting that up to about 70\% of the emission is contributed by free--free emission.

For the region `H2', we measure $\alpha = +0.2\pm 1.6$, suggesting almost 100\% thermal free--free emission. The typical brightness of the P$\alpha$ emission in that region is between 40 and $\rm 140\,\upmu Jy\,pixel^{-1}$, i.e. extinction-corrected $I_{\rm Pa\alpha}$ lie in the range $(2.5\textrm{--}8.9)\times 10^{-13}\,{\rm erg\,s^{-1}\,cm^{-2}\,arcsec^{-2}}$. Using this, we estimate $\rm EM$ between $\rm \approx 0.5\,(1)\times 10^5$ and $\rm \approx 2\,(3.5)\times 10^6\,cm^{-6}\,pc$, which corresponds to expected $S_{\rm ff}({\rm 3\,GHz})$ in the range $10\,(18)$ to $35\,(60)\,{\rm mJy\,beam^{-1}}$ for $T_{\rm e} = 5000\,(10000)$\,K. These estimates are consistent with the observed flux density between $8$ and $40\,{\rm mJy\,beam^{-1}}$, confirming that the radio continuum from this region at 3\,GHz indeed originates from free--free emission.

\subsection{Dominant synchrotron contribution in the Arches}

The emission from the Arches filaments (parts of which are labelled as A1--A3 in Fig.~\ref{fig:ymcs}) shows morphological similarities in both the 3-GHz map and the P$\alpha$ emission. However, for these regions we measure a steep spectrum ($\alpha$ between $-0.6$ and $-1.6$ in Fig.~\ref{fig:inband_spec}(b)) for the radio continuum emission. This is in contrast to the flatter spectrum found for the \hii\ regions above. To determine the nature of the radio continuum spectrum of the Arches, we studied it in conjunction with the P$\alpha$ emission in a similar manner. However, we note that missing short baselines in MeerKAT's interferometric data could lead to a lower flux-density recovery at higher sub-bands, resulting in an artificially steep spectrum. Therefore, we chose a bright region among the Arches, denoted as `A1' in Fig.~\ref{fig:ymcs}, in which we believe the effect of missing flux is less severe.

For this region, we measure a slope of $\alpha=-0.6\pm0.3.$ Following the same $S_{\rm ff}$ estimation above, and assuming the median value $A_{\rm F190N} = 3$ \citep{Dong+2011}, for the median surface brightness $F_{\rm Pa\alpha, obs} = 3.8\,{\rm \upmu Jy\,pixel^{-1}}$ in A1, we obtain $I_{\rm Pa\alpha} = 2.4 \times 10^{-14}\,{\rm erg\,s^{-1}\,cm^{-2}\,arcsec^{-2}}$. The estimated ${\rm EM}$ lies in the range $\approx (0.5 \textrm{--}1)\times 10^5\,{\rm cm^{-6}\,pc}$ for $T_{\rm e}$ between 5000 and 10000\,K, for which $S_{\rm ff}(3\,{\rm GHz})$ is expected to be between $\approx 1.2$ to $1.75\,{\rm mJy\,beam^{-1}}$. These expected free--free flux densities from P$\alpha$ emission are significantly lower than the median flux density of $3.55\,\rm mJy\,beam^{-1}$ obtained from the radio continuum map at 3\,GHz. In fact, in the brighter pixels of this region, the estimated EM are between $0.2 \times 10^5$ to $2.5\times 10^5\,{\rm cm^{-6}\,pc}$, similar to those estimated using H92$\alpha$ recombination line at 8.3094\,GHz \citep{Lang+2001}. This corresponds to $S_{\rm ff}(3\,{\rm GHz})$ between $\approx 2$ to $4.5\,{\rm mJy\,beam^{-1}}$. In the 3\,GHz radio continuum map, such pixels have flux densities of $\sim 10\,\rm mJy\,beam^{-1}$. Although it is plausible that the steepness of the spectrum is in part due to the missing zero-spacings, the significantly higher flux density compared to those expected from free--free emission indicates that $\gtrsim60\%$ of the emission in filament A1 is in fact contributed by synchrotron emission. While this estimate already provides strong evidence that this region is magnetised, a detailed polarisation analysis is necessary to confirm the orientation and distribution of the magnetic fields. A more comprehensive study of this is deferred to future work. 

\subsection{Non-thermal filaments}
\label{ssec:ntfs}

The inner $\approx\!2^{\circ}$ of the Galaxy is threaded with many  
thin radio-emitting filaments (shown beautifully in the MeerKAT 
L-band mosaic of \citealt{heywood2022}). The exact origin of these 
NTFs is still unknown, but most models 
agree that the radio emission is synchrotron from relativistic 
electrons moving along magnetic field lines \citep{Morris+1996}. 
The source of the electrons has been variously ascribed to 
the winds of massive star clusters \citep{Yusef-Zadeh2003}, 
pulsar wind nebulae \citep{Barkov+2019}, and magnetic reconnection 
in molecular clouds \citep{Serabyn+1994}, to name a few.
Measurements of the properties of these NTFs can, then, both help us 
better understand both the magnetic fields in the GC and 
potentially determine the source of the relativistic electrons.

We defer a larger population study of the NTFs in our 3~GHz 
mosaic to a future work, but here consider three prominent 
NTFs:  the Radio Arc, G0.08+0.15 (Northern Thread), and 
G359.96+0.09 (Southern Thread). These NTFs are clearly seen 
in the large mosaic of Figure~\ref{fig:totI_image} and highlighted 
in Figure~\ref{fig:ntfs}.  Following the same procedures as 
above, we generated spectra for each of these NTFs 
(Figure~\ref{fig:inband_spec} (d)) and found spectral indices of 
$\alpha = -1.3\pm0.2$, $-1.3\pm0.4$, and $-1.6\pm0.3$ for 
the Radio Arc, G0.08+0.15, and G359.96+0.09, respectively. 
These values are broadly consistent with the distribution 
of spectral indices of filaments in the 1.28~GHz MeerKAT 
map, which \citet{Yusef-Zadeh+2022} found to be normally 
distributed with a mean of $\mu_{\alpha} = -0.88$ and 
a standard deviation of $\sigma_\alpha = 0.44$.

Our spectral indices may be steeper than previously measured 
for these filaments.  For G0.08+0.15, \citet{Lang+1999} 
find a spectral index between 1.4 and 4.6~GHz of 
$\alpha_{1.4/4.6}\approx -0.5$.  However, \citet{law2008} 
measure a spectral index of $\alpha_{1.4/4.6}\approx -1$
at the same frequencies and \citet{heywood2022} find an 
in-band spectral index of $\alpha_{1.28} \approx -1$ in 
their 1.28~GHz mosaic.  Similarly for G359.96+0.09, 
\citet{LaRosa+2000} measure a spectral index of 
$\alpha_{0.33/1.4} \approx -0.6$ between 0.33 and 1.4~GHz 
while \citet{heywood2022} find an in-band spectral index of 
$\alpha_{1.28} \approx -0.9$. The greatest discrepancy 
comes from the Radio Arc, where past measurements using 
interferometers \citep{Yusef-Zadeh+1986, Anantharamaiah+1991} 
and single dish telescopes \citep{Reich+1988} find a flat 
or even slightly inverted ($\alpha \sim +0.3$) spectral 
index.  The MeerKAT 1.28~GHz spectral index map gives 
$\alpha_{1.28} \approx -0.4$ in the Radio Arc \citep{heywood2022}, 
but that is still much shallower than our measured value.

Future work will examine the larger population of NTFs 
in our GC region in both spectral index and polarisation, 
utilising the higher resolution at 3~GHz to explore the 
sub-filaments that make up many of the NTFs.

\section{Catalogue of compact sources at 3 GHz}\label{sec:sourceCat}

The complexity of emission in the GC region, spanning a large range of angular scales and surface brightness, greatly complicates the identification and robust extraction of source properties. For one, a clear definition of a `source' breaks down in the presence of the complex emission features seen in the region. More importantly, however, bright extended emission paired with image-plane negative bowls caused by missing spacings creates steep gradients too extreme to be accurately captured with smoothly varying background estimation methods usually implemented by most source-finding algorithms. To mitigate these issues, we perform two passes of source extraction. First, a `standard' source extraction was run with the Python Blob Detector and Source Finder \citep[\textsc{PyBDSF},][]{Mohan2015} using background maps generated with the Background and Noise Estimation \citep[\textsc{BANE};][]{Hancock2018} tool, which was combined with an additional source extraction run (also with \textsc{PyBDSF}) on a median-filtered map of the image. This procedure is described in detail in Wagenveld et al. (in preparation), and was performed on the MFS image. 

This procedure extracts a total of 762 sources from the image that have a peak flux density above the detection threshold of $5\sigma$. Due to the complexity of the emission in the field paired with the two-pass source extraction procedure, completeness is difficult to estimate without extensive simulations injecting and recovering mock catalogues of sources. Using the rms map created by \textsc{BANE}, we can, however, estimate completeness at a given peak flux density by taking the fraction of the image that has an rms below the specified flux density, divided by the detection threshold. We note here that due to the two-pass source extraction, this indicates a lower limit for point-like sources, as the second pass effectively increases sensitivity to compact sources in regions of bright extended emission. From this estimate, the catalogue is at least 50\% complete at $380\,\rm \upmu Jy\, beam^{-1}$, and 95\% complete above $2.1\,\rm m Jy\,beam^{-1}$.

To create a catalogue of compact sources from this source extraction run, we isolated point or unresolved sources by using the ratio of integrated to peak flux density, $S_{\rm total}/S_{\rm peak}$. Due to uncertainties in source fitting, $S_{\rm total}/S_{\rm peak}$ of compact sources follows a log-normal distribution, which must be accounted for to select a complete sample of compact sources. We computed the uncertainty on the quantity, $R=\ln(S_{\rm total}/S_{\rm peak})$,
\begin{equation}
    \sigma_{R} = \sqrt{\left(\frac{\sigma_{S_{\rm peak}}}{S_{\rm peak}}\right)^2 +\left(\frac{\sigma_{S_{\rm total}}}{S_{\rm total}}\right)^2},
\end{equation}
and selected compact sources in the catalogue with
\begin{equation}
    \ln\left(\frac{S_{\rm total}}{S_{\rm peak}}\right) < 5\,\sigma_{R}.
    \label{eq:compactness}
\end{equation}
This is a tolerant selection of compact sources in order to account for the prevalence of complex emission in the region, which can introduce further scatter in the measured source shapes. To remove any remaining sources associated with filamentary structures, which, due to large uncertainties in their measured flux densities, are selected by the compactness criterion, we removed unresolved sources with a major-to-minor axis ratio of the \textsc{PyBDSF} Gaussian fit to the source exceeding two. These criteria select 430 sources as compact, 56\% of all sources detected in the image. This criterion does exclude genuine (extended) sources, both Galactic and extragalactic, but also excludes emission features that are generally not considered to be discrete sources, such as filaments, which are ubiquitous in the GC region.

\subsection{Catalogue description}
The final catalogue of compact sources in the GC region contains the 430 compact sources selected as described above. Further analysis of the source population, unless otherwise specified, is carried out on this catalogue. The catalogue columns are detailed in Appendix~\ref{sec:cat-eg}, and primarily contain outputs from \textsc{PyBDSF}, along with parameters describing the fits to source spectra (see Sect~\ref{sec:spec_compact}).

\subsection{Spectral properties of compact sources} \label{sec:spec_compact}

To further characterise the in-band continuum spectrum of the compact sources found in the MFS image, we extracted their flux densities from each of the eight sub-band images (the broadband spectral properties for these sources, derived in combination with their detection from the \citet{heywood2022} map, are discussed in the forthcoming L-Band catalogue Rammala-Zitha et al., in preparation.). For this purpose, flux densities were measured in an aperture centred on each source; as the sources are unresolved, the aperture's size and shape (major axis, minor axis, position angle) match the synthesised beam of the image. We determined the local background mean from an annulus around the aperture, which was then subtracted from the image before determining the background rms in the same annulus, as well as the integrated flux density in the aperture. The uncertainty of each measurement is given by the local rms. The spectrum of integrated flux densities measured in the apertures for the eight sub-bands, along with the fitted flux density from the MFS image, was modelled as a power-law with $S(\nu) = S_0 (\nu/\nu_0)^{\alpha}$. Here, $S_0$ is the flux density at a reference frequency, $\nu_0 = 3.057$\,GHz. Any invalid measurements, such as negative or missing flux densities, were dropped, necessitating the requirement that valid measurements were present in at least four out of eight sub-bands for the fit to proceed. 

\begin{figure}
    \centering
    \includegraphics[width=\hsize]{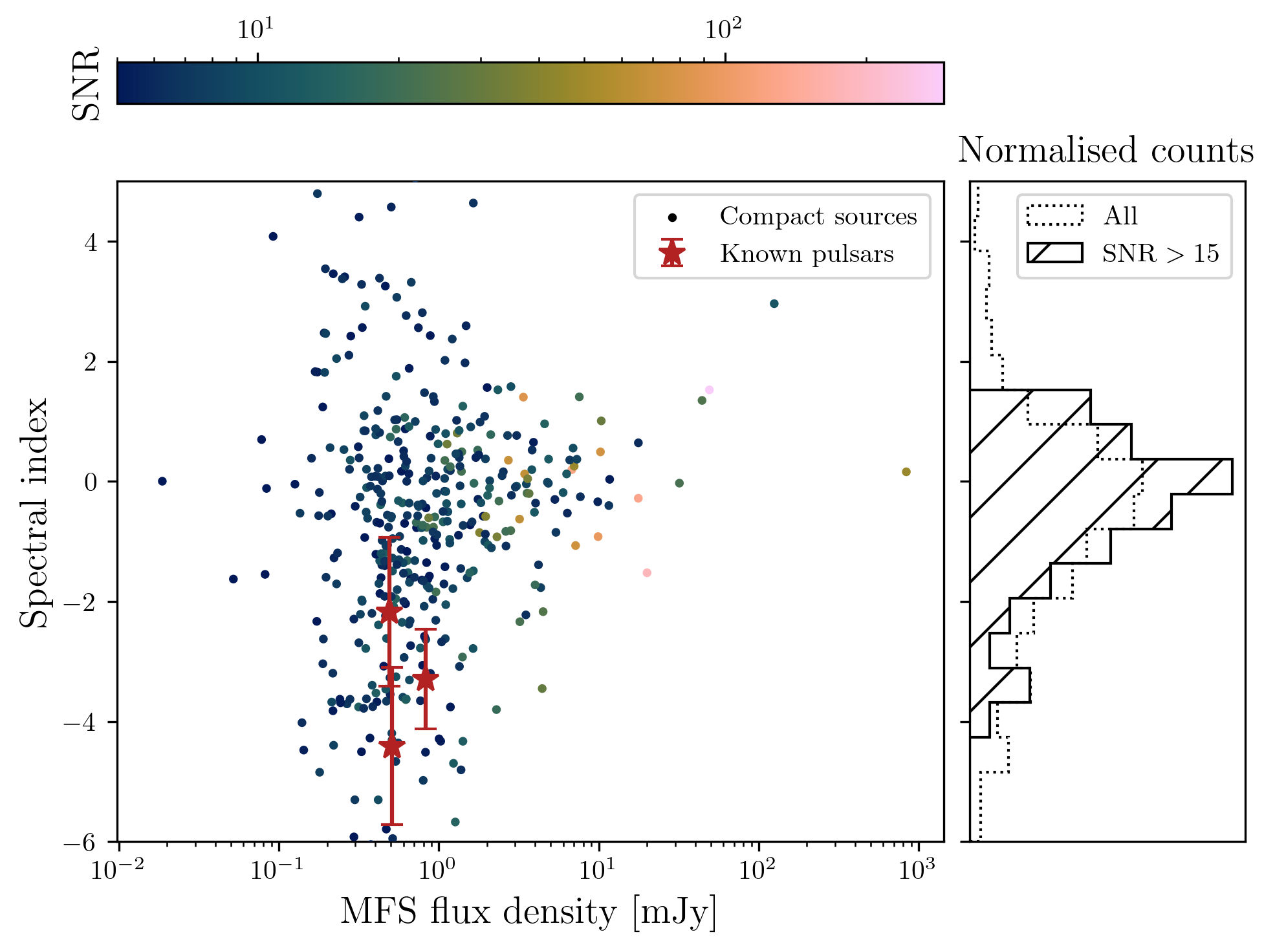}
    \caption{Spectral indices of all compact sources extracted from the GC image. Left: As a function of flux density, coloured by S/N. The three known pulsars in the field are indicated by the red stars, including the uncertainties from the spectral index fit, showing that they have steep spectra in the catalogue. The error bars of other sources are omitted for visual clarity. Right: Spectral index histogram for both the full sample (dotted) and only sources with S/N > 15 (hatched solid histogram), both normalised by area.}
    \label{fig:spectral_indices}
\end{figure}

The resulting spectral indices are included in the catalogue, and
the distribution of spectral index $\alpha$ as a function of the MFS flux density is shown in Fig.~\ref{fig:spectral_indices}. These show a significant variance, which reduces with a higher signal-to-noise ratio (S/N), which we define as the ratio between the peak flux density of the source and the local noise (Isl\_rms in the catalogue), as measured in the MFS image. Since the full band is divided into eight sub-bands, sources with an S/N < 15 in the MFS image are likely not detected in all bands, making their spectral indices less reliable. For the 55 sources that have S/N > 15, there is also an inherent spread in spectral indices due to the variety of source populations in the GC. The distribution as shown in Fig.~\ref{fig:spectral_indices} peaks at a spectral index of zero. A purely extragalactic population has an expected spectral index distribution which peaks at $\alpha=-0.75$ \citep[e.g.][]{Condon1984}. Even in the S-band, which will be somewhat biased towards shallower spectra, the spectral index distribution will still be around $\alpha=-0.6$ \citep[see][for spectral indices of extragalactic sources with MeerKAT in the S-band]{ranchod2025}. Thus, we can conclude here that extragalactic sources do not dominate the overall compact source population, and the majority of compact sources are not synchrotron-emitting. The population thus likely comprises a number of different types of Galactic sources. As the distribution of $\alpha$ peaks at 0, likely sources include thermal emitters such as ultra-compact H{\sc ii} regions \citep[$\alpha\sim0$;][]{Kalcheva2018} and young stellar objects \citep[YSO,][]{Nguyen2021}, although background active galactic nucleus cores also have flat spectra. While the distribution of reliable (S/N > 15) spectral indices cuts off at $\alpha\approx1.5$, there is an appreciable population of negative steep-spectrum sources. A likely candidate for this population is pulsars, which are known to have steep spectra \citep[$\overline{\alpha}=-1.4$,][]{Bates2013}. In fact, the three known pulsars in this field are highlighted in Fig.~\ref{fig:spectral_indices}, showing that they indeed have such steep spectral indices. These are further discussed in Sect.~\ref{ssec:points}.

\subsection{Source counts in the GC region} \label{sec:logNlogS}

The spectral index distribution of compact sources found in the GC region is significantly different from that typically observed for fields dominated by extragalactic sources that have $\alpha \approx -0.7$ and dispersion $\sigma_\alpha \approx 0.2$ \citep[e.g.][]{Wilson1972, Condon1984, Tucci2011, Singh2014, An2021}. This indicates that the population of the unresolved sources in the vicinity of the GC are different compared to the typical extragalactic sky.

While it is difficult to classify individual compact sources as Galactic or extragalactic, we can assess the properties of the compact source population as a whole. This is done by computing differential source counts, a standard measure in extragalactic radio surveys to compare the flux density distribution of (compact) sources with those from other observed and simulated surveys. Although it is common in the context of extragalactic source populations to use Euclidean normalisation, we here compute the brightness-weighted differential source counts instead \citep[see e.g.][]{Matthews2021a}. This normalisation shows how much the source population contributes to the overall sky brightness as a function of flux density. It is computed as $S^{2}\,{\rm d}N/{\rm d}S$ , where $S$ is the flux density and ${\rm d}N/{\rm d}S$ is the number of sources within the flux density bin $S \pm {\rm d}S/2$. As the extragalactic radio sky is dominated by distant sources, their source counts are expected to be statistically similar for any given region of the sky. Surveys and detailed simulations of extragalactic radio source populations have shown that this is indeed the case \citep[e.g.][]{wilman2008,Heywood2013,trecs2019,Matthews2021a}, which makes it possible to detect any deviation from an extragalactic-dominated radio sky and to quantify its excess at different flux densities. It is therefore interesting to compare the source counts, as a function of flux density, in the GC region to glean insights into the (compact) source population.

\begin{figure}
    \centering
    \begin{tabular}{ccc}
      \includegraphics[width=\hsize]{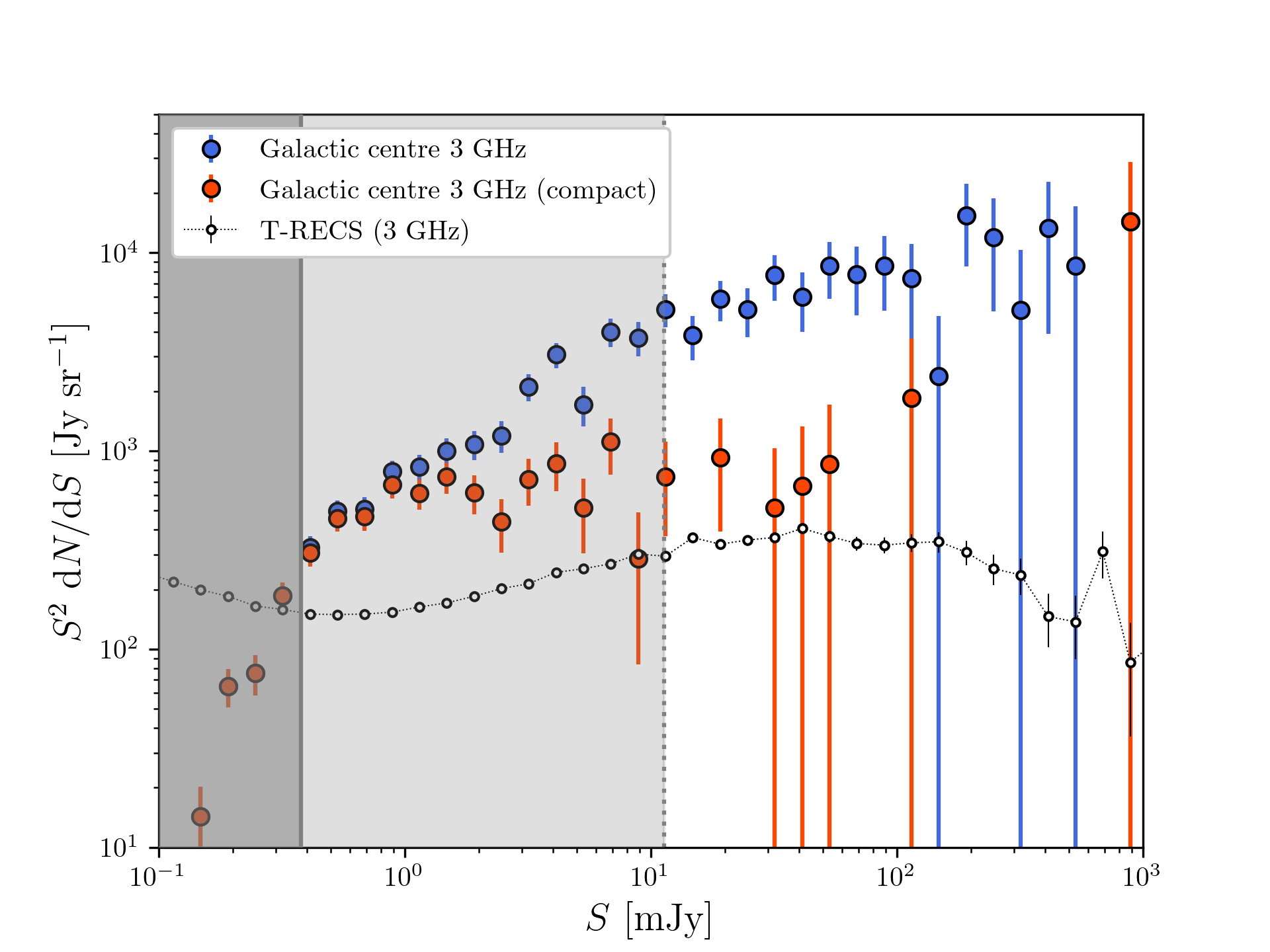}
    \end{tabular}
    \caption{Brightness-weighted source counts in the GC field at 3 GHz are shown for the full detected source population (blue) and for compact sources only (orange), alongside simulated extragalactic source counts from T-RECS (open circles). The dark grey band marks the 50\% completeness threshold of our observations towards point sources at 3\,GHz, while the light grey band extends to 50\% completeness threshold of the largest sources in the GC image.}
    \label{fig:logNlogS}
\end{figure}

In Fig.~\ref{fig:logNlogS}, we show the brightness-weighted differential source counts of the sources detected at 3 GHz, for the compact source catalogue (orange data points), as well as all sources detected in the image, regardless of size or shape (blue data points). These are compared to the expected source counts for typical extragalactic sources obtained with the Tiered Radio Extralactic Continuum Simulation (T-RECS) at 3 GHz \citep[black data points;][]{trecs2019}. The dark grey region in Fig.~\ref{fig:logNlogS} indicates flux densities below the 50\% compact source completeness limit, as determined above. As the source counts fall below the extragalactic expectation in this regime, the catalogue is clearly highly incomplete at these flux densities. The completeness limit for extended sources is not as straightforward to compute; however, an estimate can be made from the size distribution of sources, which extends to 30 times the beam size. This leads to a 50\% completeness limit of the largest sources of 11 mJy, indicated by the light grey region. Where the catalogue is complete, it is clear that the sources detected in the MMGPS-Sgr\,A* footprint significantly differ from extragalactic sources, indicating that the bulk of the sources detected at 3 GHz are primarily of Galactic origin. Further restricting the population to include only compact sources (orange points), which excludes Galactic extended sources (and a small subset of extragalactic sources), the excess remains significant at flux densities below 70 mJy. Integrating all source counts above the 50\% completeness threshold, we obtain 670 sources overall in the GC region, of which 340 are compact sources. As a comparison, only 115 sources are expected from integrating the T-RECS counts. This is a factor of 3-6 increase in the amount of sources compared to the expectation for an extragalactic field, depending on whether we include all or only compact sources in the comparison. 

This large excess firmly establishes that a significant population of (compact) sources found in the image are, in fact, Galactic. Hence, it is plausible that a majority of compact sources within the central square degree of the GC, i.e. a radius of about 70\,pc around Sgr\,A*, are Galactic sources. Interestingly, the source counts in the Galactic plane at 5.8\,GHz from the GLOSTAR data \citep{medina2019}, and unclassified compact sources in GLOSTAR and THOR surveys \citep{chakraborty2020}, are consistent with the extragalactic source counts. This suggests that even compared to the Galactic plane, compact sources in GC have an over-density of Galactic sources.

Assuming that the majority of the observed excess in compact source counts is indeed due to sources in the GC, 
%allows us to 
we can then 
estimate their radio luminosities. Fig.~\ref{fig:logNlogS} shows a clear bump around $S\sim 1$\,mJy, which is even more pronounced in the raw number counts. Taking 1\,mJy as a characteristic brightness for these sources, we can calculate a corresponding radio pseudo-luminosity ($L_{\rm rad} = S_{\nu}D^2$).  For a GC distance of $D=8.3$\,kpc, this gives a pseudo-luminosity of $\approx 70$\,mJy\,kpc$^2$. 
Assuming a shallow spectral slope associated with thermal emission, this value is consistent with the faint and compact end of the compact H{\sc ii} region population observed at 5\,GHz \citep{Kalcheva2018}. Young stellar bjectss are not as luminous, and thus would be too faint to be detected in the GC with these observations \citep{Purser2021}. Radio pulsars are also unlikely to contribute significantly to this excess population since $\approx 70$\,mJy\,kpc$^2$ is at the extreme end of their luminosity distribution \citep{Faucher2006}. Given these considerations, many of these compact sources are likely to be ultra-compact H{\sc ii} regions (UCH{\sc ii}), which is consistent with the observed spectral index distribution in Fig.~\ref{fig:spectral_indices}. We note that on the faint side of the 1\,mJy bump, the decrease is caused by incompleteness, suggesting that this bump could represent the bright end of a larger population of compact sources in the GC. These sources would occupy the luminosity gap between UCH{\sc ii} and YSO jets seen in \citet{Kalcheva2018}, presenting an as-yet unprobed population of Galactic radio sources.

\subsection{Notable compact sources at 3 GHz}
\label{ssec:points}
Here we present the in-band spectra of a few notable sources from 
the compact source catalogue. While not exhaustive, we have selected 
a few different types of sources to demonstrate the data products 
available in the compact source catalogue.  Since pulsars are a main 
science driver of our survey, particular interest 
will be paid to them here.

With the resolution of our 3~GHz image, we can resolve Sgr~A* from 
the bright thermal emission of the mini-spiral (Fig.~\ref{sec:spec_compact} (a)). 
Extracting the spectrum from eight sub-bands and fitting a power law of the form 
$S(\nu) \propto\nu^{\alpha}$, we find  a spectral index of 
$\alpha = +0.2 \pm 0.6$. 
%\rsw{This uncertainty is too large, as can be seen in the spectrum plot} 
This result is consistent with previous measurements of  
$\alpha \approx +0.17$ found by \citet{Falcke+1998} and 
$\alpha = +0.11\pm0.03$ by \citet{An+2005}. We demonstrate in a separate letter 
%(K.~Kaur et al., accepted)
that, using the long-baseline antennas, these data can also be used to monitor the variability of Sgr\,A* at these frequencies \citep[][]{Kaur2026}.  

The bright source, G359.87+0.18, is thought to be an FR-II galaxy seen through the GC \citep{Lazio+1999}. 
In Fig.~\ref{sec:spec_compact} (b), we can barely resolve the 
three components for this source.  The brighter two components are overlapping, and 
the third is detected as a compact source.  The spectrum 
of the compact source appears to be flat 
with a spectral index of $\alpha= 0.0 \pm 0.5$.  This is  shallower 
than the $\alpha \approx -1.1$ measured by \citet{Lazio+1999} 
between 1.5 and 8.5~GHz with the VLA, but differs only by 
$\approx 2\sigma$ given our uncertainties. 

Projected on the sky, the source N3 appears 
within a bright thread of NTFs in the Radio Arc (Fig.~\ref{sec:spec_compact} (c)), 
but the line-of-sight distance to the source is not known \citep{Yusef-Zadeh+1987}. 
Indeed, the nature of this source remains mysterious. \citet{Ludovici+2016} conducted 
observations of the source from $2$--$49~{\rm GHz}$ and found a broken power 
law spectrum with a low-frequency ($2$--$6~{\rm GHz}$) spectral index of 
$\alpha_{\rm low} = +0.56 \pm 0.13$ and a high frequency ($10$--$36~{\rm GHz}$) 
spectral index of $\alpha_{\rm high} = -0.86\pm 0.11$. 
We find a much more inverted spectrum in 3~GHz data, with an in-band 
spectral index of $\alpha = +1.3 \pm 0.2$.  
However, comparison with previous single-frequency measurements indicates 
that the flux density of the source is variable on decade timescales.  
Since \citet{Ludovici+2016} conducted their observations in 2013 and 
2014, the flux densities and spectral index may have changed since then.  
Our full survey will measure any spectral changes on month-to-year timescales, 
which could help determine the nature of N3.

Another bright radio source, 2LC~0.097-0.166,  
is coincident with a mid-infrared compact source and is a candidate 
YSO \citep{Filli+2002} with OH maser emission 
\citep{Qiao+2018}. The source has been detected in the radio at 1.4~GHz 
and 5~GHz with a spectral index of $\alpha_5^{1.4} \approx +1.2$ 
\citep{Lazio+2008, Becker+1994}.  We measure an in-band spectral index 
at 3~GHz of $\alpha = +1.5\pm0.1$ (Fig.~\ref{sec:spec_compact} (d)).

We also examined radio pulsars that are detected as point sources in the field. PSR~J1746$-$2856 is a bright 
radio pulsar discovered at 3~GHz with a period-averaged flux density of 
0.76~mJy \citep{Johnston+2006}.  The pulsar has a reported flux density 
measurements of 0.11~mJy at 5.9~GHz \citep{Dexter+2017} and $0.10\pm0.02$~mJy 
at 6.5~GHz \citep{Bates+2011}.  Assuming no flux variation over time, these 
values give a spectral index of $\alpha \approx -2.7$, which is consistent 
with an in-band spectral index of $\alpha = -2.2 \pm 0.7$ measured 
by \citet{Schnitzeler+2016}.  We find a 3~GHz spectral index of 
$\alpha = -3.3 \pm 0.8$ (Fig.~\ref{sec:spec_compact} (e)), which agrees well 
with the literature values.

With a spin period of $P=187~{\rm ms}$, PSR~J1745$-$2912 is the fastest 
spinning known pulsar in our GC field.  It is also the most scattered in 
the time domain, with a 3.1~GHz temporal broadening time of 
$\tau_{\rm sc, 3.1} = 25\pm 3~{\rm ms}$ \citep{Johnston+2006}.  
We clearly detect the pulsar in our 3~GHz MFS image (${\rm S/N} \approx 10)$ 
with a flux density of $S = 0.32\pm 0.03~{\rm mJy}$ (Fig.~\ref{sec:spec_compact} (f)). 
This is a bit larger than the 3~GHz pulsed flux density of $S \approx 0.12~{\rm mJy}$ 
reported by \citet{Johnston+2006}, which may be a result of scattering or variability 
intrinsic to the pulsar. The spectrum has considerable scatter, but our power-law fit gives a 
spectral index of $\alpha = -4.4 \pm 1.3$.   

In addition to imaging, time-domain pulsar searching is also done for 
each MMGPS observation.  The pulsar search in the GC has already produced four 
new discoveries\footnote{MMGPS-SGRA on \url{https://www.trapum.org/discoveries/}}, 
which will be presented in a future publication (Padmanabh et al., in preparation).
One of these new pulsars, PSR~J1746$-$2900, is sufficiently bright that it 
was included in our compact source catalogue. Though it was detected as a compact 
source, the image in Fig.~\ref{sec:spec_compact} (g) clearly shows a slightly curved tail-like structure.  

From the six previously known radio pulsars in our field of view, 
we detect two (PSR~J1746$-$2856 and PSR~J1745$-$2912)  
as radio compact sources in our 3~GHz map.  
Of the four remaining known pulsars, three cannot be seen due to bright background emission in the nuclear region (PSR~J1745$-$2900) or the Sickle region around the Quintuplet cluster (PSR~J1746$-$2850 and PSR~J1746$-$2849), and one (PSR~J1745$-$2910) lacks a sufficiently precise localisation to positively identify a corresponding radio compact source.  Our future work with full-Stokes imaging should allow for the detection of these presumably polarised sources currently hidden in mostly unpolarised thermal emission.

\section{Summary and outlook}\label{sec:discussion}

In this paper, we presented the first uniform-sensitivity, high-dynamic-range, total-intensity image of the central square degree around Sgr A* at 3 GHz, obtained with the MeerKAT telescope as part of the MMGPS-Sgr\,A*  survey. From this image, we showed that radio emission from extended structures at this frequency comes from free-free emission for some regions and synchrotron from others. We also extracted a catalogue of compact sources, providing a census of compact sources in the region in the S-band.  We found that a significant fraction of these sources is indicative of a Galactic origin, and their in-band spectra indicate that at this frequency, they are dominated by flat-spectrum sources. This is further corroborated by the source count distribution, which shows a significant deviation from that expected for extragalactic sources (see Sec.~\ref{sec:logNlogS}). Further analysis of the pseudo-luminosities of the excess sources, assuming they are located at the GC distance, suggests that they are likely ultra-compact H{\sc ii} regions. However, we caution that this interpretation is dependent on the assumed distance. Consequently, studies that may use these sources, such as Faraday rotation-based studies that probe the magnetic fields in the GC through polarised compact sources and RM-grids, should carefully consider the distances to these sources and the possibility that some may be foreground objects.

The dataset presented here is the first epoch of an ongoing survey of the inner region of the GC in the S-band. Future work will include full Stokes polarimetry, multiple observing epochs, and a time-domain pulsar search.  With these data products, our survey will be able to quantify the variability of Sgr~A* at low frequencies \citep[][]{Kaur2026}, search for transient phenomena in the GC, map the magneto-ionic environment through rotation measure (RM) synthesis, and identify candidate radio pulsars as unresolved, circularly polarised sources with steep spectra, with the possibility for simultaneous confirmation via beamformed periodicity searches.

These first 8-hour observations establish the statistical and observational baseline required to constrain the demographics and detectability of compact sources in the central Galactic environment. With the remaining survey time and the incredible sensitivity of the MeerKAT radio telescope, the full MMGPS-Sgr\,A*  survey will deliver the first long-term, high-sensitivity, high-resolution monitoring campaign of the GC environment in the S-band. The resulting dataset will uniquely combine time-domain, continuum, spectral, polarimetric and Faraday-structure diagnostics within a single homogeneous survey. Thus, the MMGPS-Sgr\,A*  survey will move studies of the GC beyond isolated discoveries towards a unified population-level characterisation of its source population and environment, while providing a statistically grounded S-band view of the environment around Sgr~A*. This will form the foundation for future studies of the GC dynamics. 

\section*{Data availability}
The full catalogue of compact sources with the description in Table \ref{tab:table_desc} and the corresponding total intensity mosaic are available in the electronic format at the CDS via via \url{https://cdsarc.cds.unistra.fr/
viz-bin/cat/J/A+A/716/A18}.  

\begin{acknowledgements}
The MeerKAT telescope is operated by the South African Radio Astronomy Observatory, which is a facility of the National Research Foundation, an agency of the Department of Science and Innovation. This work has made use of the “MPIfR S-band receiver system” designed, constructed and maintained by funding of the MPI für Radioastronomie and the Max-Planck-Society. We acknowledge data storage and computational facilities by the University of Bielefeld which are hosted by the Forschungszentrum Jülich and that were funded by German Federal Ministry of Education and Research (BMBF) projects D-LOFAR IV (05A17PBA) and D-MeerKAT-II (05A20PBA), as well as technical and operational support by BMBF projects D-LOFAR 2.0 (05A20PB1) and D-LOFAR-ERIC (05A23PB1), and German Research Foundation (DFG) project PUNCH4NFDI (460248186). A.B gratefully acknowledges the financial support provided by the German Federal Ministry of Research, Technology and Space (BMFTR) in the framework of the Knowledge creates perspectives for the region!, for the project StStG – DZA – Aufbauphase: Deutsches Zentrum f\"ur Astrophysik, Gro{\ss}forschungszentrum in der s\"achsischen Lausitz: Aufbauphase 2026, grant number 03WSP1746. V.V.K and R.S.W acknowledges continuing support from the Max Planck Society and financial support from the European Research Council (ERC) starting grant COMPACT (Grant agreement number: 101078094). A.M.J. thanks the Max Planck Society for their support. A.M.J and S. K. acknowledge support from the CRC1601 (SFB 1601 sub-projects A1, A2 and B2) funded by the DFG (German Research Foundation) – 500700252. Part of this work was funded by the Deutsche Forschungsgemeinschaft (DFG, German Research Foundation) under Germany’s Excellence Strategy EXC 3037– 533607693 – Our Dynamic Universe.
\end{acknowledgements}

%-------------------------------------------------------------------

\bibliographystyle{aa}
\bibliography{references}

\begin{appendix}
\onecolumn

\section{Estimation of free--free emission from P$\alpha$} \label{app:freefree}

We have used {HST}'s narrow-band P$\alpha$ image as a tracer of the thermal free--free emission. For this, we first correct the observed P$\alpha$ intensity ($I_{\rm Pa\alpha,obs}$) for extinction ($A_{\rm F190N}$) determined at a nearby wavelength $1.9\,\upmu$m reported in \citet{Dong+2011}. The extinction corrected P$\alpha$ intensity ($I_{\rm Pa\alpha}$) is computed as $I_{\rm Pa\alpha} = I_{\rm Pa\alpha, obs} \times 10^{A_{\rm F190N}/2.5}$. $I_{\rm Pa\alpha}$ was then converted to the expected H$\alpha$ intensity ($I_{\rm H\alpha}$) using the line strength ratios listed in Table~14.2 of \citet{Draine2011book} as,
%. From the values of these transition ratios, the conversion is given as,
\begin{align}
\begin{split}
I_{\rm H\alpha} & = 7.4815\,\times\,I_{\rm Pa\alpha}\,\textrm{ for}~ T_{\rm e} = 5000\,{\rm K}\\   
                & = 8.5119\,\times\,I_{\rm Pa\alpha}\, \textrm{ for}~ T_{\rm e} = 10000\,{\rm K}.
\end{split}
\label{eq:Pa2Ha}
\end{align}
Here, $T_{\rm e}$ is the electron temperature. Note that, the P$\alpha$ image is available in units of $\rm \upmu Jy\,pixel^{-1}$, which we first converted to flux density ($F_\nu$) units of $\rm \upmu Jy\,arcsec^{-2}$. $F_\nu$ was then converted to intensity using the relation,
\begin{equation}
I_{\rm Pa\alpha} = F_\nu\,{\rm d}\nu = F_\nu\,c\,{\rm d}\lambda/\lambda_{\rm Pa\alpha}^2. 
\end{equation}
Here, ${\rm d}\lambda = 0.019\,\upmu$m is the width of the {HST}/NICMOS \texttt{F187N} narrow-band filter, and $\lambda_{\rm Pa\alpha} = 1.8784\,\upmu$m is the wavelength of hydrogen P$\alpha$ transition line.

For `Case\,B' hydrogen recombination, $I_{\rm H\alpha}$ and emission measure (EM) are related as \citep{VallsGabaud1998},
\begin{equation}
    \left[\frac{\rm EM}{\rm cm^{-6}\,pc}\right] = 4.52 \times 10^{17}\, \left[\frac{T_{\rm e}}{\rm 10^4\,K}\right]^{1.017} \, 10^{{290}/{T_{\rm e}}} \, \left[\frac{I_{\rm H\alpha}}{\rm erg\,s^{-1}cm^{-2}arcsec^{-2}} \right].
    \label{eq:em}
\end{equation}
EM is related to the free--free optical depth ($\tau_{\rm ff}$) of the warm ionised gas as follows, accounting for the  contribution of singly ionised helium at a ratio of 0.08 with respect to ionised hydrogen)
\begin{equation}
    \tau_{\rm ff} = 8.235\times 10^{-2}\,T_{\rm e}^{-1.35}\,\left[\frac{\nu}{\rm GHz}\right]^{-2.1}\,(1.08)\,\left[\frac{\rm EM}{\rm cm^{-6}\,pc}\right].
    \label{eq:tauc}
\end{equation}
The free--free flux density, $S_{\rm ff}(\nu)$, can then be computed in the Rayleigh-Jeans approximation as,
\begin{equation}
    \left[\frac{S_{\rm ff}(\nu)}{\rm Jy\,beam^{-1}}\right] = 8.18\times 10^{-7}\,\left[\frac{\nu}{\rm GHz}\right]^2\left[\frac{\theta_{\rm maj} \times \theta_{\rm min}}{\rm arcsec^2}\right]\,T_{\rm e}\,(1 - {\rm e}^{-\tau_{\rm ff}}),
    \label{eq:ff}
\end{equation}
where, $\theta_{\rm maj}$ and $\theta_{\rm min}$ are the FWHM of the major and minor axes of the synthesised beam, which in our case, $\theta_{\rm maj} = \theta_{\rm min} = 2.6\,{\rm arcsec}$. In the main text, to account for the different pixel sizes of the P$\alpha$ and 3\,GHz images, appropriate scaling was applied so that comparison of the estimated $S_{\rm ff}$ in $\rm Jy\,beam^{-1}$ could be made.

\section{Catalogue columns}\label{sec:cat-eg}

\begin{table*}[h!]
    \centering
    \caption{Description of catalogue columns.}
    \begin{tabular}{c l l}
    \hline
    Index & Name & Description \\
    \hline 
    1 & Image\_id & Image from which the source was extracted, either \texttt{GC} (original image) or \texttt{GC\_FILT} (filtered image). \\
    2 &  Source\_name & Name of the source following IAU convention (MMGPS JHHMMSS.ss$\pm$HHMMSS.s). \\
    3 & RA & Right ascension (J2000) of the source. \\
    4 & E\_RA & Error (1$\sigma$) on right ascension of the source, from \textsc{PyBDSF}. \\
    5 & DEC & Declination (J2000) of the source. \\
    6 & E\_DEC & Error (1$\sigma$) on declination of the source, from \textsc{PyBDSF}. \\
    7 & GLON & Galactic longitude of the source. \\
    8 & GLAT & Galactic latitude of the source. \\
    9 & Total\_flux & Integrated flux density of the source based on Gaussian component fits, from \textsc{PyBDSF}. \\
    10 & E\_Total\_flux & Error (1$\sigma$) on Total\_flux, from \textsc{PyBDSF}. \\
    11 & Peak\_flux & Peak flux density of the source, from \textsc{PyBDSF}. \\
    12 & E\_Peak\_flux & Error (1$\sigma$) on peak flux density of the source, from \textsc{PyBDSF}. \\
    13 & Isl\_rms & Average background rms of the island on which the source is located. \\
    14 & Isl\_mean & Average background mean of the island on which the source is located. \\
    15 & Alpha & In-band spectral index determined from a power law fit to aperture measurements over frequency. \\
    16 & E\_Alpha & Error (1$\sigma$) on in-band spectral index of the source. \\
    17 & Fit\_Flux & Flux density at the reference frequency (3.057 GHz), as determined from the power law fit to aperture \\ & & measurements over frequency. \\
    18 & NSPW & Number of channels used for the aperture measurements to determine spectral index. \\ 
    \hline
    \end{tabular}
    \label{tab:table_desc}
\end{table*}

\section{Example sources}\label{sec:exampleSources }

\begin{figure*}
    \centering
    \begin{subfigure}[t]{0.48\textwidth}
        \centering
        \includegraphics[width=\linewidth]{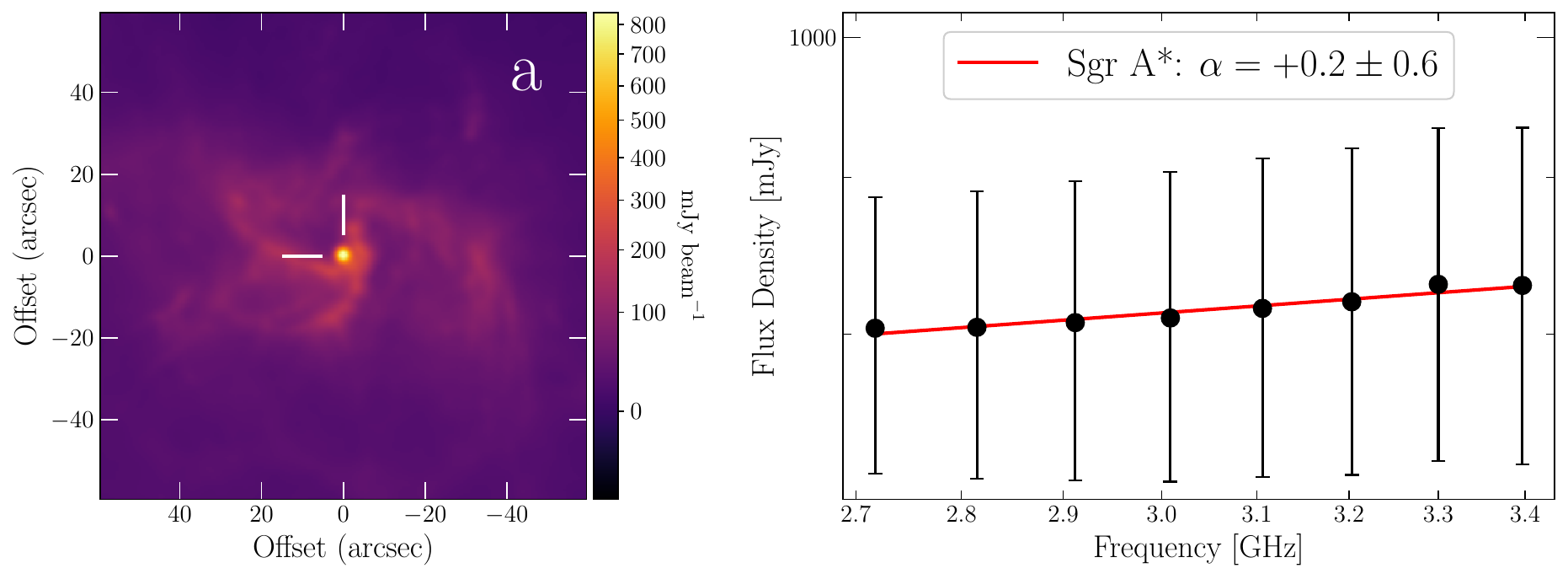}
    \end{subfigure}
    \hfill
    \begin{subfigure}[t]{0.48\textwidth}
        \centering
        \includegraphics[width=\linewidth]{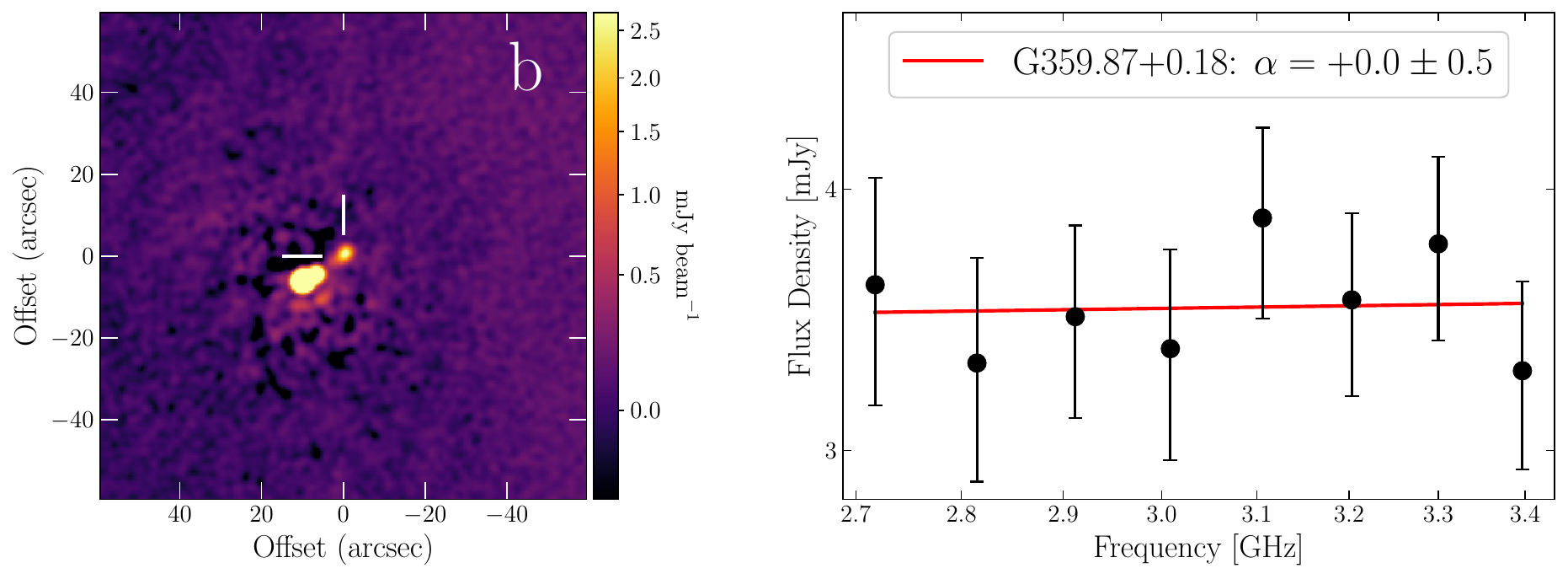}
    \end{subfigure}

    \begin{subfigure}[t]{0.48\textwidth}
        \centering
        \includegraphics[width=\linewidth]{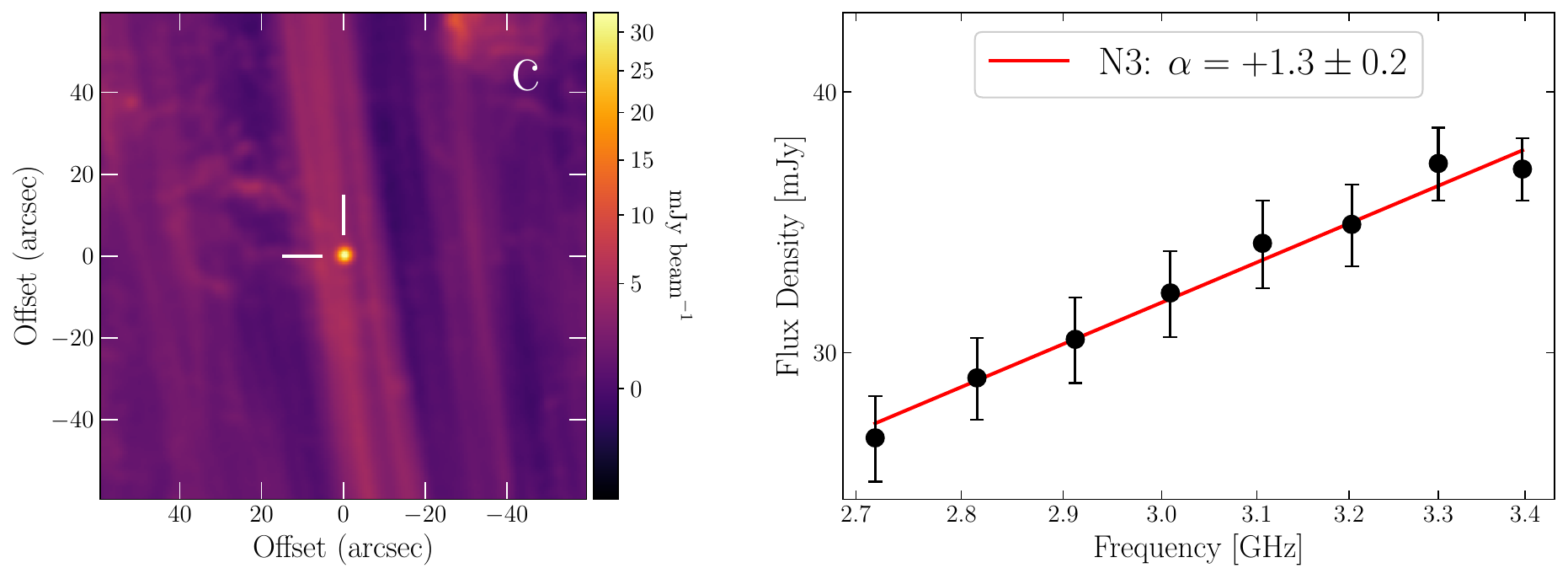}
    \end{subfigure}
    \hfill
    \begin{subfigure}[t]{0.48\textwidth}
        \centering
        \includegraphics[width=\linewidth]{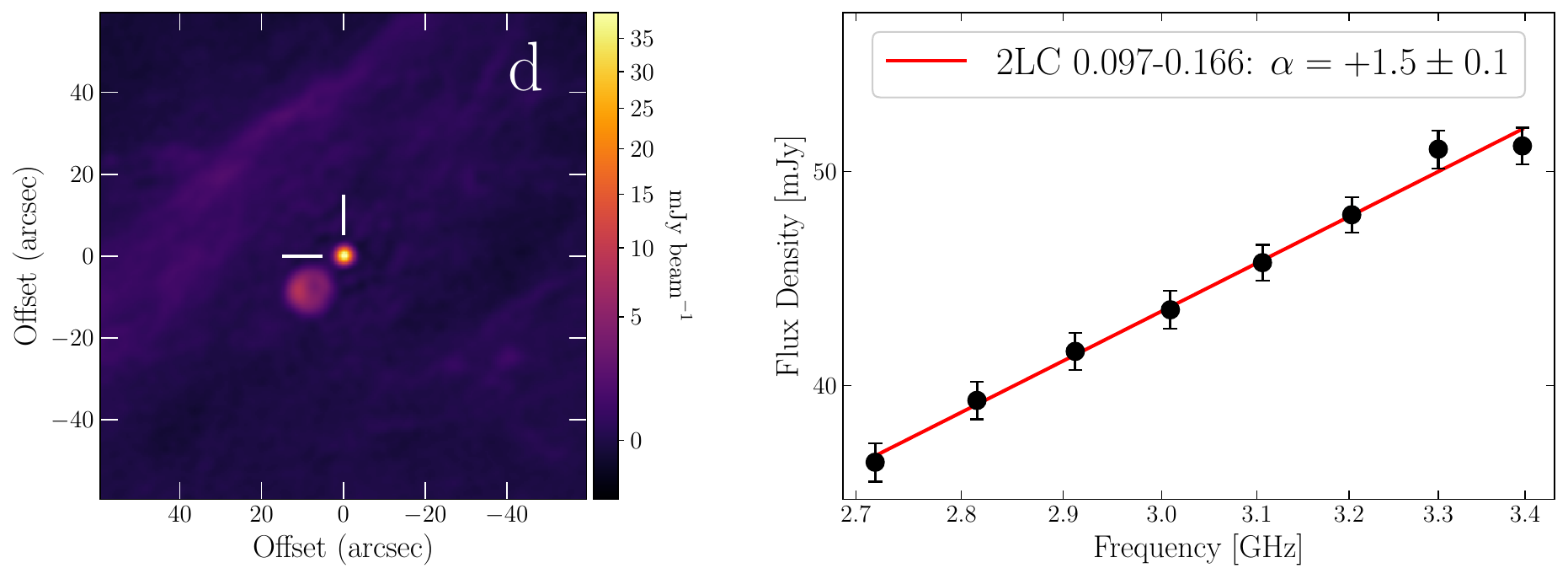}
    \end{subfigure}

    % Row 3
    \begin{subfigure}[t]{0.48\textwidth}
        \centering
        \includegraphics[width=\linewidth]{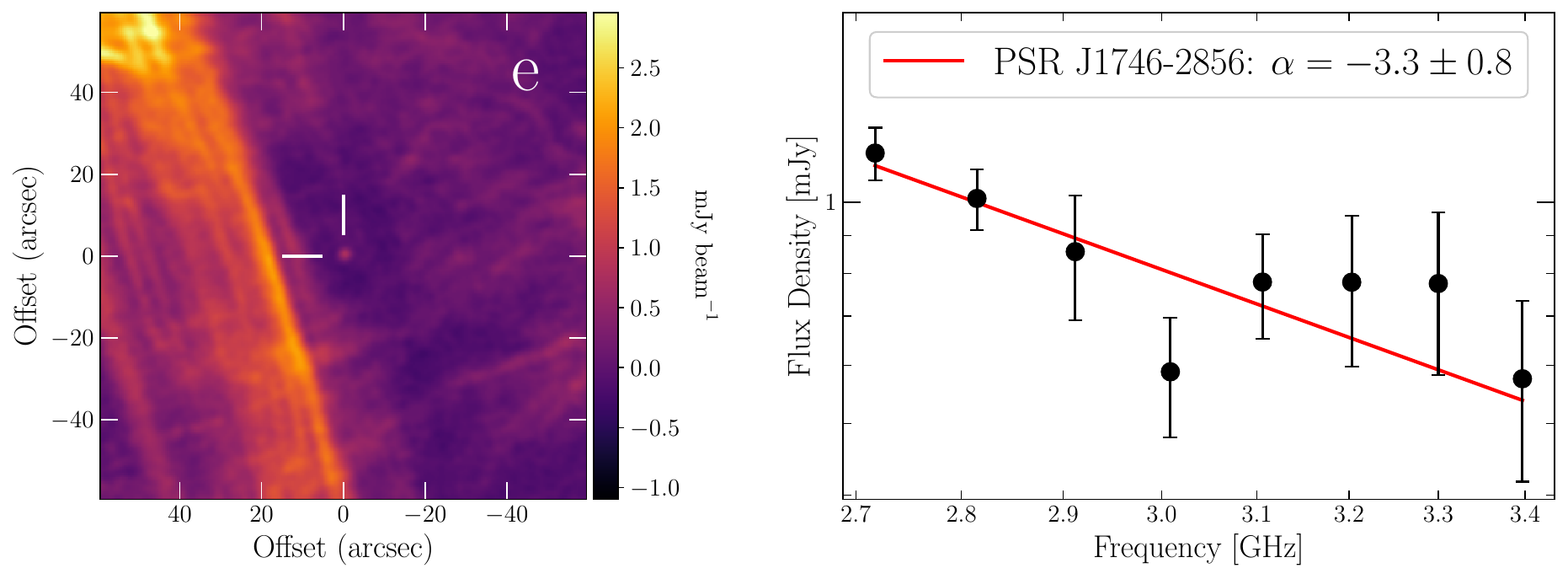}
    \end{subfigure}
    \hfill
    \begin{subfigure}[t]{0.48\textwidth}
        \centering
        \includegraphics[width=\linewidth]{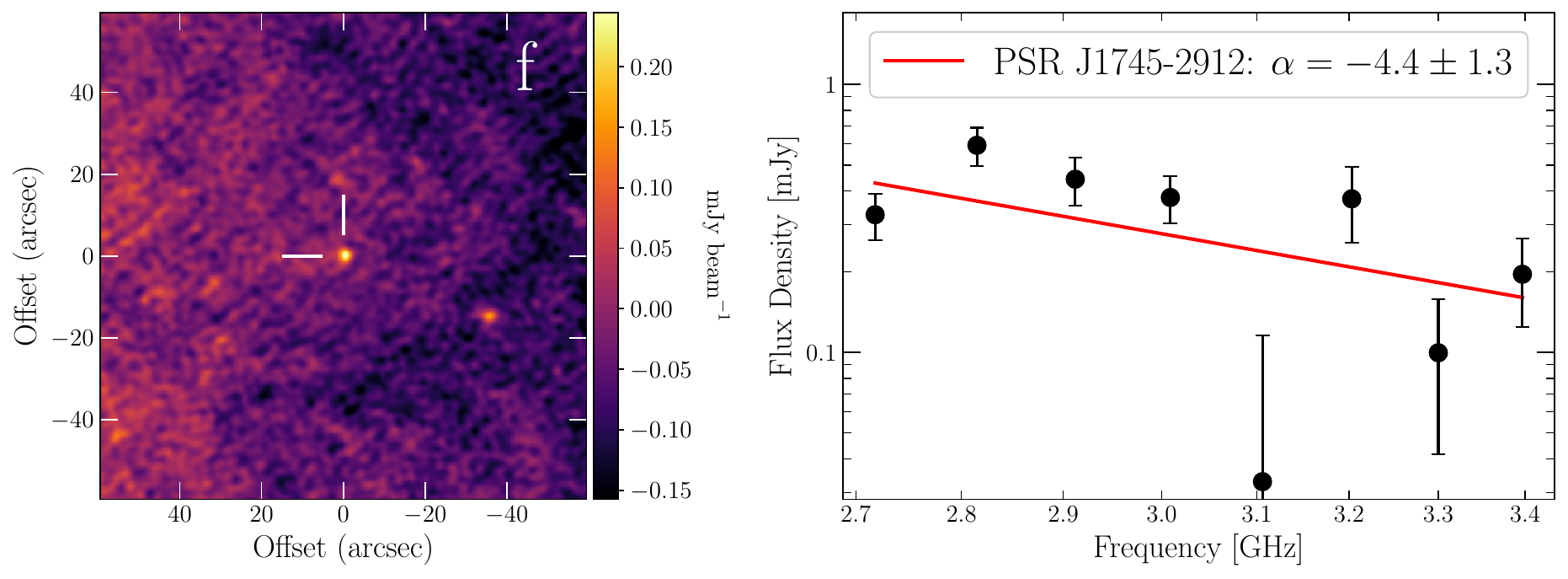}
    \end{subfigure}

    % Row 4
    \begin{subfigure}[t]{0.48\textwidth}
        \centering
        \includegraphics[width=\linewidth]{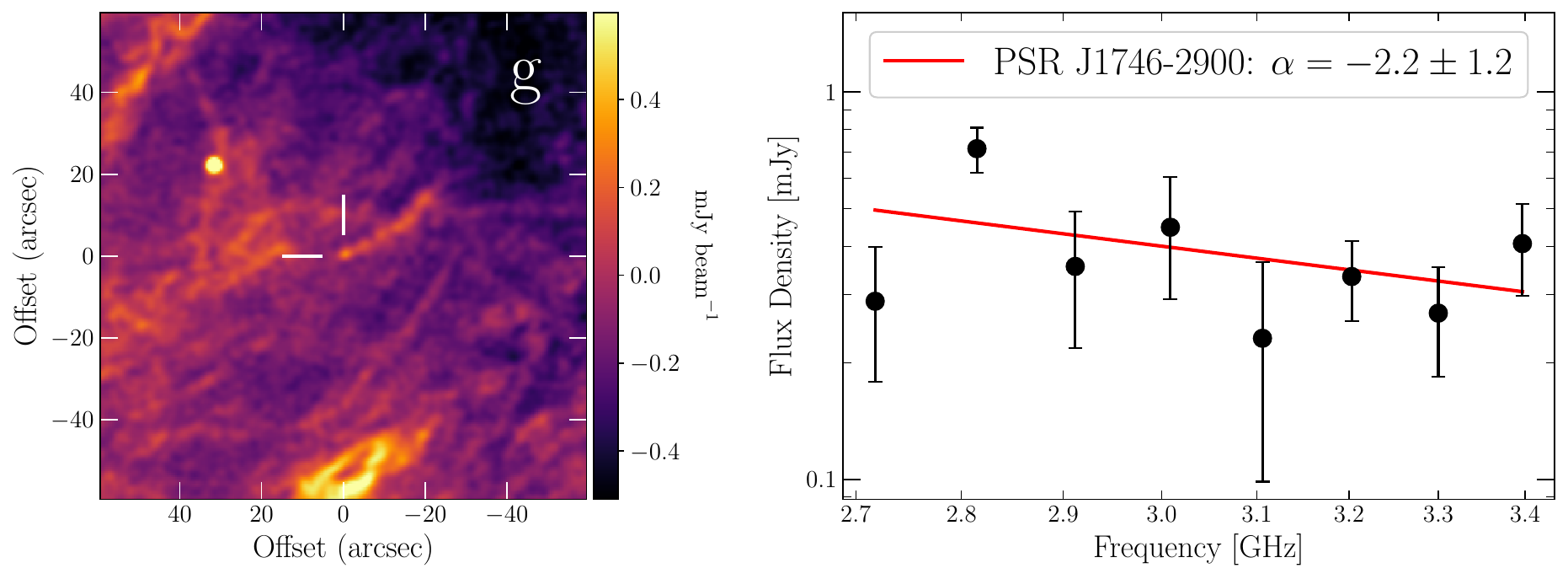}
    \end{subfigure}

    \caption{
    Cutout images (left) and spectra (right) for the sources discussed in
    Section~\ref{ssec:points}. The following source IDs and positions are in each panel.
    Panel~(a) Sgr~A*, $(\ell,b)=(359\fdg944,-0\fdg046)$.
    Panel~(b) G359.87+0.18, $(\ell,b)=(359\fdg869,+0\fdg180)$.
    Panel~(c) N3, $(\ell,b)=(0\fdg170,-0\fdg084)$.
    Panel~(d) 2LC~0.097-0.166, $(\ell,b)=(0\fdg097,-0\fdg165)$.
    Panel~(e) PSR~J1746$-$2856, $(\ell,b)=(0\fdg126,-0\fdg233)$.
    Panel~(f) PSR~J1745$-$2912, $(\ell,b)=(359\fdg787,-0\fdg175)$.
    Panel~(g) PSR~J1746$-$2900, $(\ell,b)=(0\fdg034,-0\fdg179)$.
    The source of interest is at the centre of the image.
    All cutouts are in the Galactic reference frame, with Galactic
    longitude increasing to the left and latitude increasing upwards.
    The spectra and best-fit power-law spectral indices are from our
    compact-source catalogue and are discussed in
    Section~\ref{sec:spec_compact}.
    }
    \label{fig:src_spectra}
\end{figure*}

\end{appendix}

\end{document}